\documentclass[10pt]{scrartcl}

\usepackage[OT1]{fontenc}
\usepackage[utf8]{inputenc}
\usepackage[english]{babel}

\usepackage{microtype}

\setkomafont{disposition}{\normalfont\normalcolor\bfseries}
\setkomafont{section}{\fontsize{11pt}{13pt}\selectfont}
\setkomafont{subsection}{\fontsize{10pt}{13pt}\selectfont}

\usepackage{amsmath,amssymb,amsthm}
\usepackage{mathrsfs,bm,dsfont}
\usepackage{nicematrix}

\usepackage{graphicx}
\usepackage{booktabs}
\usepackage[numbers]{natbib}
\usepackage{placeins}
\usepackage{pgfplots}
\usepackage{pgfplotstable}
\usepgfplotslibrary{groupplots}
\pgfplotsset{compat=1.18}

\usepackage[
    letterpaper,
    left=20mm,
    right=20mm,
    top=18mm,
    bottom=24mm
]{geometry}

\usepackage{hyperref}

\usepackage{float}
\usepackage{xcolor}

\usepackage[format=plain,
            singlelinecheck=false,
            indention=0em,
            labelfont=bf]{caption}

\usepackage[bb=boondox]{mathalfa}

\newcommand{\email}[1]{\footnote{\texttt{#1}}}

\newcommand{\dd}{\mathrm d}
\newcommand{\prin}{\mathrm{prin}}

\setkomafont{caption}{\small}
\setkomafont{captionlabel}{\bfseries}
\begin{document}


\title{\fontsize{16pt}{19pt}\selectfont Your paper title}

\begin{center}
    {\fontsize{14pt}{19pt}\selectfont \textbf{Penrose Limit and the Stability
of Lovelock Black Holes} \\[1.2em]}
{Radouane Gannouji$^{1 }$\email{radouane.gannouji@pucv.cl},
Javiera Riffo Valdés$^{1 }$\email{javiera.riffo.v@mail.pucv.cl},
Marcelo Rozas-Rojas$^{1,2 }$\email{marcelo.rozas.r@mail.pucv.cl},
Lilianne Tapia Pérez$^{1,2 }$\email{lilianne.tapia.p@mail.pucv.cl} \\[0.9em]}
{\small $^{1\,}$Instituto de Física, Pontificia Universidad Católica de Valparaíso Av. Brasil 2950, Valparaíso, Chile.\\
$^{2\,}$Departamento de Física, Universidad Técnica Federico Santa María Casilla 110-V, Valparaíso, Chile.}
\end{center}

\vspace{1em}

\begin{abstract}
In higher-curvature gravity, gravitons propagate on effective metrics that
depend on their polarization, so the eikonal response of a black hole need not
be controlled by its photon sphere. We study this in Lovelock gravity, where the
kinetic signs and characteristic speeds of the tensor, vector and scalar
sectors, read from the quadratic action, are fixed by a single background
function. Near each effective light ring, the Penrose limit of these metrics
gives a plane wave that describes damped resonances, trapped modes and caustics;
continued to negative wells of the potential, it gives modes growing at a rate
proportional to $\ell$, the signature of a loss of hyperbolicity. The photon
sphere is controlled by vector gravitons and is unique and unstable for regular,
ghost-free, asymptotically flat black holes. Lovelock corrections split the
eikonal frequencies of the three polarizations at first order, but their damping
rates only from cubic order. Hyperbolicity is lost outside every regular black
hole with a ghost region, positive heat capacity, a turning point of its
temperature, or an extremal or near-extremal horizon. In cubic Lovelock gravity
in seven dimensions, black holes with hyperbolic exteriors need masses well above the coupling
scale, yet can host stable effective light rings invisible to null geodesics.
\end{abstract}

\section{Introduction}
\label{sec:introduction}

Circular null geodesics, or light rings, organize the high-frequency response of black holes. An unstable light ring traps waves of large angular momentum, which leak away at the rate at which neighbouring null rays separate from the orbit. For a static, spherically symmetric black hole this picture gives the eikonal quasinormal spectrum $\omega\simeq L\,\Omega_c-i\left(n+\tfrac12\right)\lambda_c$, with $L=\ell+(D-3)/2\gg1$, where $\Omega_c$ is the orbital frequency of the light ring and $\lambda_c$ the Lyapunov exponent of its radial instability~\cite{1972ApJ...172L..95G,Ferrari:1984zz,Mashhoon:1985cya,1985ApJ...291L..33S,Cardoso:2008bp,Dolan:2009nk,Decanini:2010fz}; see~\cite{Kokkotas:1999bd,Berti:2009kk,Konoplya:2011qq} for reviews. The same orbits shape the response in the time domain: null rays that wind around the black hole refocus at caustics, and the singular part of the Green function changes character at each caustic crossing, following, in four dimensions, a fourfold cycle~\cite{Casals:2009zh,Dolan:2011fh,Zenginoglu:2012xe,Harte:2012uw}. Stable light rings play the opposite role: they confine modes that decay very slowly, a property that has been associated with nonlinear instabilities of ultracompact objects~\cite{Cardoso:2014sna,Keir:2014oka}. Light rings are also constrained topologically. In smooth horizonless ultracompact objects formed by collapse they come in pairs, one of which is stable when the null energy condition holds~\cite{Cunha:2017qtt}, whereas asymptotically flat four-dimensional black holes have at least one unstable light ring~\cite{Cunha:2020azh,Wei:2020rbh}.

The spectral and caustic properties above are local to the orbit, and the Penrose limit isolates them. Under a scaling of coordinates adapted to a null geodesic, combined with a rescaling of the metric, the neighbourhood of the geodesic becomes a plane wave~\cite{Penrose1976}, a construction widely used in string theory~\cite{Gueven:2000ru,Blau:2002dy,Berenstein:2002jq}. In null Fermi coordinates the plane-wave profile is the transverse curvature along the geodesic~\cite{Blau:2006ar}, so the limit retains precisely the tidal information that governs neighbouring rays. For a circular null orbit of a static, spherically symmetric black hole the profile is constant and contains only $\Omega_c$ and $\lambda_c$; the wave equation then reduces to harmonic oscillators in the angular directions and an inverted oscillator in the radial one. This reduction reproduces the eikonal quasinormal modes of warped AdS$_3$, Schwarzschild and Kerr black holes~\cite{Fransen:2023eqj}. For a broad class of axisymmetric black holes with separable geodesic equations, the frequencies of the plane wave determine the Lyapunov exponents, the orbital and precession frequencies and the eikonal quasinormal modes of the photon ring~\cite{Giataganas:2024hil}, and the description has been extended to quadratic quasinormal modes~\cite{Fransen:2025cgv}. Since plane waves focus null geodesics~\cite{Penrose:1965rx} and admit exact Green functions, they also show explicitly how waves are modified by their passage through caustics~\cite{Harte:2012uw}.

In general relativity every massless field propagates on the null cone of the spacetime metric, so a single photon sphere controls the eikonal response of all perturbations. This universality is lost in higher-curvature theories, where gravitational perturbations propagate along the characteristic cones of effective metrics that depend on the background curvature and differ between graviton polarizations~\cite{Aragone:1987jm,Choquet-Bruhat:1988jdt,Izumi:2014loa,Reall:2014pwa}. Gravitons can then travel faster than light: the resulting causality violations and time advances have been used to constrain higher-curvature couplings~\cite{Brigante:2007nu,Brigante:2008gz,Camanho:2009hu,Camanho:2014apa}, and time advances also arise around small black holes~\cite{Papallo:2015rna}. For the same reason, gravitational eikonal quasinormal modes need not follow from the photon sphere~\cite{Konoplya:2017wot}, a correspondence that has limitations even for test fields~\cite{Khanna:2016yow,Konoplya:2022gjp}. They are instead fixed by the extrema of the effective potential of each sector, which reflect the causal structure of the field equations~\cite{Glampedakis:2019dqh,Chowdhury:2024uzd}. Each polarization therefore has its own effective light rings, which need not coincide with the photon sphere and need not be null rays of the physical metric. This raises the questions of how these rings are related to the photon sphere of the spacetime, whether they can be stable, and what happens when a stable and an unstable ring merge.

Lovelock gravity is the natural setting in which to address these questions. It is the most general metric theory in $D$ dimensions with second-order field equations~\cite{Lanczos:1938sf,Lovelock:1971yv}, so its perturbations have well-defined characteristic cones, and its quadratic member, the Gauss--Bonnet term, appears in the low-energy limit of string theory~\cite{Zwiebach:1985uq,Zumino:1985dp,Boulware:1985wk}. Static black holes follow from an algebraic equation for a single function~\cite{Boulware:1985wk,Wheeler:1985nh,Wheeler:1985qd,Myers:1988ze,Cai:2003kt}; a generalized Birkhoff theorem makes them the generic spherically symmetric vacuum solutions~\cite{Zegers:2005vx,Deser:2005gr}, and the field equations integrate to a generalized Misner--Sharp mass~\cite{Maeda:2007uu,Cai:2008mh}. These black holes may have several horizons and several branches~\cite{Camanho:2011rj,Padmanabhan:2013xyr}. Their gravitational perturbations separate into tensor, vector and scalar sectors, each governed by a master equation~\cite{Kodama:2003jz,Dotti:2005sq,Gleiser:2005ra,Takahashi:2009dz,Takahashi:2010ye}.

Small Lovelock black holes are unstable. The instability was first found for Einstein--Gauss--Bonnet black holes in five and six dimensions~\cite{Dotti:2004sh,Gleiser:2005ra,Beroiz:2007gp,Konoplya:2008ix} and then shown to affect small black holes of Lovelock theories with an Einstein term in every dimension, through the tensor sector in even dimensions and the scalar sector in odd ones~\cite{Takahashi:2009dz,Takahashi:2009xh,Takahashi:2010gz}. Its domain in coupling space has been mapped in~\cite{Konoplya:2017lhs}, and in pure Lovelock theories, which keep a single order of the action~\cite{Cai:2006pq,Dadhich:2012cv}, stability depends on the dimension~\cite{Gannouji:2013eka,Gannouji:2019gnb}. The growth rate increases without bound with the multipole number, which reflects a change of signature of one of the effective metrics outside the horizon~\cite{Reall:2014pwa}: the equations of motion cease to be hyperbolic and the initial-value problem is ill posed, which is more severe than an instability. Even at weak coupling, the equations are in general not strongly hyperbolic in harmonic gauge~\cite{Papallo:2017qvl}, although a well-posed formulation exists in modified harmonic gauges~\cite{Kovacs:2020ywu}. It is natural to ask which properties of a black hole force this loss of hyperbolicity.

The thermodynamics of Lovelock black holes also departs from that of general relativity. Small black holes can have positive heat capacity~\cite{Myers:1988ze,Cai:2003kt}, and cubic and higher Lovelock terms allow uncharged black holes with degenerate horizons \cite{Dehghani:2005vh,Camanho:2011rj}. For black branes, local thermodynamic stability is tied to dynamical stability~\cite{Gubser:2000mm,Reall:2001ag,Hollands:2012sf}. Heat capacity, however, characterizes a family of solutions, whereas hyperbolicity concerns the propagation of perturbations on each of them, and it is not obvious whether the two are related.

We address these questions in two steps. We first read the principal part of
each graviton sector directly from the quadratic Lovelock action: its kinetic
sign and its angular characteristic speed are both fixed by a single background
function, introduced in~\cite{Takahashi:2009dz,Takahashi:2010ye}, and its first
two derivatives. We then take the Penrose limit of the resulting effective
geometries; because the limit is taken after linearizing on the black-hole
background, the full Lovelock structure is retained. Near each of its light rings, every polarization then sees a plane wave fixed by the orbital frequency and the Lyapunov exponent of the ring. This plane wave describes the damped resonances of unstable rings, the trapped oscillations of stable ones and the refocusing of wave packets at caustics. It fixes the local spectrum near each ring; the global spectrum requires matching to the rest of the exterior. The construction continues to effective metrics whose angular coefficient
changes sign; there it yields modes that grow at a rate proportional to $L$,
the form in which loss of hyperbolicity appears in a mode
analysis~\cite{Reall:2014pwa}.

This extends previous work in two directions. Penrose limits have so far been
taken around light rings of the spacetime metric~\cite{Fransen:2023eqj,Giataganas:2024hil}, and the
eikonal modes of Lovelock black holes have been related to the null geodesics
of the effective metrics~\cite{Chowdhury:2024uzd}; here these metrics and their kinetic
signs follow directly from the quadratic action, and the plane wave also
describes stable rings, their mergers and negative wells. The eikonal
instability of small black holes has been identified with a loss of
hyperbolicity~\cite{Reall:2014pwa} and its domain mapped in coupling space~\cite{Konoplya:2017lhs};
here its occurrence is tied to properties of the black hole itself, namely
ghosts, positive heat capacity and degenerate horizons.

The photon sphere of the spacetime turns out to be controlled by vector gravitons. For regular, ghost-free, asymptotically flat black holes with a nonextremal horizon, it is unique and unstable. More generally, the ratio of its Lyapunov exponent to its orbital frequency is fixed by the angular speed of vector gravitons, so a stable photon sphere can only occur where the vector sector has lost hyperbolicity. Vector gravitons are also superluminal exactly where the Ricci curvature of the spacetime defocuses nonradial null rays, a vacuum counterpart of the link between superluminal propagation and violations of the null energy condition~\cite{Dubovsky:2005xd,Izumi:2014loa}. A Lovelock correction of any order splits the oscillation frequencies of the three polarizations from that of the photon sphere at first order, whereas the first-order degeneracy of their damping rates in Gauss--Bonnet gravity~\cite{Konoplya:2017wot,Chowdhury:2024uzd} does not extend to cubic and higher corrections. Finally, when a stable and an unstable effective light ring merge, the damping rate of the resonances scales as $L^{-1/5}$, a regime beyond the quadratic Penrose limit.

We also find that hyperbolicity is lost in several generic situations. An exterior in which tensor and scalar gravitons propagate hyperbolically is automatically free of ghosts. For fixed couplings, an exact identity relates the variation of the horizon temperature along a family of black holes to the scalar characteristic speed throughout the exterior. As a result, a regular ghost-free black hole with positive heat capacity, or at a turning point of its temperature, cannot have a hyperbolic exterior. Extremal black holes and all sufficiently near-extremal ones cannot have one either, so no smooth family of black holes with hyperbolic exteriors can approach a degenerate horizon of finite radius and finite order.

The paper is organized as follows. Sec.~\ref{sec:penrose} constructs the Penrose limit of a light ring in a general static, spherically symmetric effective metric, and Sec.~\ref{sec:perturbations} derives the principal quadratic action of Lovelock gravity for tensor, vector and scalar perturbations. Sec.~\ref{sec:sectors} applies the construction to these three sectors and to the photon sphere, Sec.~\ref{sec:revised-light-rings} counts the effective light rings and resolves their mergers, Sec.~\ref{sec:hyperbolicity} analyses the loss of hyperbolicity, and Sec. \ref{sec:example} illustrates these results for cubic Lovelock gravity in seven dimensions. We conclude in Sec. \ref{conclusion}.

\section{Penrose limit of a light ring}
\label{sec:penrose}

The construction in this section uses no field equations. It applies to any
field whose principal symbol is that of the wave operator of a static,
spherically symmetric effective metric, which need not be the spacetime
metric; in Sec.~\ref{sec:sectors} these will be the propagation metrics of the
three graviton polarizations.
Sec.~\ref{sec:circular} locates the circular null rays of such a metric and
their radial stability. Sec.~\ref{sec:planewave} takes the Penrose limit
around a real light ring, and Secs.~\ref{subsec:oscillators}
and~\ref{sec:penrose-local-propagator} use the resulting plane wave to obtain the local
resonance spectrum, the propagator and the caustic structure, following~\cite{Harte:2012uw,Fransen:2023eqj,Giataganas:2024hil}. Because the angular coefficient of these metrics can diverge or change sign, Sec.~\ref{sec:beyond} extends the
analysis to metrics whose inverse angular coefficient $h^{-1}$ vanishes or
changes sign. There it yields growing modes, which is how the loss of
hyperbolicity studied in Sec.~\ref{sec:hyperbolicity} appears in a mode
analysis.

\subsection{Circular null rays}
\label{sec:circular}

We consider null propagation in a static, spherically symmetric effective geometry,
\begin{equation}
  \mathrm{d}s^2_{\mathrm{eff}} = -f(r)\,\mathrm{d}t^2 + \frac{\mathrm{d}r^2}{g(r)} + h(r)\,\mathrm{d}\Omega^2_{D-2},
  \label{eq:geff}
\end{equation}
with $f$ and $g$ smooth and positive in the exterior region. Until Sec.~\ref{sec:beyond} we also take $h$ finite and positive.

By spherical symmetry, we may restrict the motion to an equatorial great circle parametrized by $\phi$. With overdots denoting derivatives with respect to an affine parameter $\sigma$, the conserved energy $E=-p_t$, the angular momentum $J=p_\phi$ and the radial momentum $p_r$ satisfy
\begin{equation}
  E = f\dot t, \qquad J = h\dot\phi, \qquad p_r = \frac{\dot r}{g},
  \label{eq:conserved}
\end{equation}
and the null Hamiltonian is
\begin{equation}
  2\mathcal{H} = -\frac{E^2}{f} + g p_r^2 + \frac{J^2}{h} = \frac{-E^2+J^2V}{f} + g p_r^2, \qquad V(r) = \frac{f(r)}{h(r)}.
  \label{eq:Hnull}
\end{equation}
A stationary radial configuration at $r=r_c$, with $J\neq0$, satisfies
\begin{equation}
  p_r = 0, \qquad V'(r_c) = 0, \qquad E^2 = J^2V(r_c).
  \label{eq:stationary}
\end{equation}
For $V(r_c)>0$, it is a real circular null ray. A subscript $c$ denotes evaluation at $r_c$. Near any stationary point, $r=r_c+\delta r$, the constraint $\mathcal{H}=0$ reads
\begin{equation}
  E^2 - J^2V(r_c) = f_cg_c\,\delta p_r^2 + \frac{J^2}{2}V''(r_c)\,\delta r^2 + \cdots.
  \label{eq:quadform}
\end{equation}
Its right-hand side, divided by $2f_c$, is the quadratic part of $\mathcal{H}$, which generates the linearized flow at fixed $E$ and $J$,
\begin{equation}
  \frac{\mathrm{d}^2\delta r}{\mathrm{d}\sigma^2} = \Lambda_c^2\,\delta r, \qquad \Lambda_c^2 = -\frac{J^2g_c}{2f_c}V''(r_c).
  \label{eq:Lambda}
\end{equation}
The radial form is confining at a nondegenerate minimum of $V$ and an inverted oscillator at a nondegenerate maximum; if $V''(r_c)=0$, higher-order terms are required (Sec.~\ref{sec:merger}). The normalization of $\Lambda_c$ depends on that of $\sigma$, or equivalently on $J$.

For a real ray, the time coordinate provides another parametrization, with $\dot t_c=E/f_c$. The orbital frequency relative to $t$ is
\begin{equation}
  \Omega_c^2 = \left(\frac{\mathrm{d}\phi}{\mathrm{d}t}\right)_c^2 = V(r_c),
  \label{eq:Omega}
\end{equation}
and radial perturbations obey
\begin{equation}
  \frac{\mathrm{d}^2\delta r}{\mathrm{d}t^2} = \lambda_c^2\,\delta r, \qquad
  \lambda_c^2 = \left(\frac{f_c}{E}\right)^2\Lambda_c^2 = -\frac{g_ch_c}{2}V''(r_c) = \frac{g_c}{2}\left[\frac{f_ch''(r_c)}{h_c} - f''(r_c)\right].
  \label{eq:lambda}
\end{equation}
A positive maximum is thus an unstable light ring with Lyapunov exponent $\lambda_c>0$, and at a positive minimum radial displacements oscillate with frequency $\sqrt{-\lambda_c^2}$. Unlike $r_c$ and $\Omega_c$, these radial scales depend on $g$.

\subsection{The plane-wave limit}
\label{sec:planewave}

The Penrose limit isolates the tidal dynamics around the circular
null orbit. We derive the Penrose limit around a real circular null ray,
for which $V(r_c)>0$, and normalize the affine parameter $u$ so that
$u=t$ along the reference ray. 
The transverse directions consist of one radial direction and
$D-3$ angular directions orthogonal to the orbit.

Let $z^I$ describe small angular displacements away from the
orbital great circle. Near the orbit, the unit-sphere metric is
\begin{align}
\dd\Omega_{D-2}^2
=(1-z^2)\dd\phi^2+\delta_{IJ}\dd z^I\dd z^J
+\mathcal{O}(z^2\dd z^2)+\mathcal{O}(z^4\dd \phi^2),
\qquad z^2=\delta_{IJ}z^Iz^J.
\end{align}
We zoom into the neighbourhood of the ray by writing
\begin{align}
t=u-\frac{\epsilon^2}{2f_c}v,\qquad
\phi=\Omega_cu+\frac{\epsilon^2\Omega_c}{2f_c}v,\qquad 
r=r_c+\epsilon\sqrt{g_c}\,x,\qquad 
z^I=\frac{\epsilon}{\sqrt{h_c}}y^I.
\label{eq:penrose-coordinates}
\end{align}
The reference ray lies at $v=x=y^I=0$, while $x$ and $y^I$
measure radial and angular separations from it.

The null condition removes the constant contribution to
$\dd u^2$, and the circular-orbit condition removes the
linear radial contribution:
\begin{align}
-f_c+h_c\Omega_c^2=0,
\qquad
-f_c'+h_c'\Omega_c^2=0.
\end{align}
The first surviving radial term therefore measures the
relative acceleration of neighbouring rays,
\begin{align}
\frac{\epsilon^2g_c}{2}
\left[-f_c''+\frac{f_ch_c''}{h_c}\right]
x^2\dd u^2
=\epsilon^2\lambda_c^2x^2\dd u^2.
\end{align}
Angular displacements contribute
$-\epsilon^2\Omega_c^2\delta_{IJ}y^Iy^J\dd u^2$.
The remaining terms give
$2\epsilon^2\dd u\,\dd v$ and the flat transverse metric
$\epsilon^2(\dd x^2+\delta_{IJ}\dd y^I\dd y^J)$.
After rescaling the line element by $\epsilon^{-2}$ and
taking $\epsilon\to0$, we obtain
\begin{align}
\dd s_{\mathrm P}^2
=2\dd u\,\dd v+\dd x^2+\delta_{IJ}\dd y^I\dd y^J
+\left(\lambda_c^2x^2
-\Omega_c^2\delta_{IJ}y^Iy^J\right)\dd u^2.
\label{eq:plane-wave}
\end{align}
The physical content of this geometry is read directly from
the transverse geodesic equations,
\begin{align}
\frac{\dd^2x}{\dd u^2}=\lambda_c^2x,
\qquad
\frac{\dd^2y^I}{\dd u^2}=-\Omega_c^2y^I.
\end{align}
The radial direction retains the instability or oscillatory
motion of the original light ring, while the angular directions
undergo oscillatory focusing at the orbital frequency.
The two light-ring scales, $\lambda_c$ and $\Omega_c$, thus
become the tidal scales of the plane wave.

These scales are unchanged by a smooth, positive conformal
rescaling of the effective metric. Under
\begin{align}
f\longrightarrow Cf,\qquad
g\longrightarrow \frac{g}{C},\qquad
h\longrightarrow Ch,
\end{align}
both $V=f/h$ and $gh$ remain unchanged. Consequently, the orbit
position, its frequency $\Omega_c$, and its radial exponent
$\lambda_c$ are the same for every conformal representative
that is regular at the orbit. This matters in Sec.~\ref{sec:sectors}, where the principal symbol of each
polarization fixes its effective metric only up to such a factor.

\subsection{Damped resonances and trapped modes}
\label{subsec:oscillators}

The plane-wave geometry reduces the local wave dynamics near a light ring to a set of oscillators. For the plane-wave metric \eqref{eq:plane-wave}, the massless wave equation $\Box_{\mathrm P}\Phi=0$ is governed by
\begin{align}
\Box_{\mathrm P}
=2\partial_u\partial_v+\partial_x^2
+\delta^{IJ}\partial_{y^I}\partial_{y^J}
-\left(\lambda_c^2x^2
-\Omega_c^2\delta_{IJ}y^Iy^J\right)\partial_v^2.
\label{eq:plane-operator}
\end{align}
Choosing the orientation of the reference orbit so that
$\Omega_c>0$, we consider separated solutions
\begin{align}
\Phi=e^{ip_vv-i\omega_u u}X(x)Y(y),
\qquad p_v>0.
\end{align}
The relation between $\omega_u$ and the original frequency $\omega$
follows from the phase transformation
\begin{align}
-i\omega t+im\phi
=-i(\omega-m\Omega_c)u
+i\frac{\epsilon^2}{2f_c}(\omega+m\Omega_c)v,
\label{eq:phase}
\end{align}
which identifies
\begin{align}
\omega_u=\omega-m\Omega_c,\qquad
p_v=\frac{\epsilon^2}{2f_c}(\omega+m\Omega_c).
\end{align}
Normalizability in the $D-3$ transverse angular directions gives
\begin{align}
\left[-\delta^{IJ}\partial_{y^I}\partial_{y^J}
+p_v^2\Omega_c^2\delta_{IJ}y^Iy^J\right]Y
=p_v\Omega_c(2N_\perp+D-3)Y,
\label{eq:angular-oscillator}
\end{align}
where $N_\perp\in\mathbb N_0$ is the total angular oscillator
excitation number. The radial equation is consequently
\begin{align}
X''+\left[p_v^2\lambda_c^2x^2
+2p_v\mathcal E\right]X=0,
\qquad
\mathcal E
=\omega_u-\Omega_c\left(N_\perp+\frac{D-3}{2}\right).
\label{eq:radial-oscillator}
\end{align}
With
\begin{align}
L=m+N_\perp+\frac{D-3}{2},
\label{eq:L}
\end{align}
the radial spectral parameter becomes
$\mathcal E=\omega-L\Omega_c$. Near the orbital great circle, a spherical harmonic of degree $\ell$ and
azimuthal number $m$ has $\ell=m+N_\perp$, so $L=\ell+(D-3)/2$.

For $\lambda_c^2>0$, the radial problem is an inverted oscillator.
Taking $\lambda_c>0$, the outgoing branch on each side of the
orbit has quadratic phase $p_v\lambda_c x^2/2$.
The substitution
\begin{align}
z=e^{-i\pi/4}\sqrt{2p_v\lambda_c}\,x,\qquad
\nu=-\frac12+\frac{i\mathcal E}{\lambda_c}
\end{align}
reduces \eqref{eq:radial-oscillator} to the parabolic-cylinder equation
\begin{align}
\frac{\dd^2X}{\dd z^2}
+\left(\nu+\frac12-\frac{z^2}{4}\right)X=0.
\end{align}
The solution $D_\nu(z)$ is outgoing as $x\to+\infty$.
When expanded as \(x\to-\infty\), this solution contains an incoming component whose amplitude is proportional to \(\Gamma(-\nu)^{-1}\). 
The outgoing condition
therefore selects $\nu=n$, $n\in\mathbb N_0$, and yields
\begin{align}
\mathcal E=-i\lambda_c\left(n+\frac12\right).
\label{eq:outgoing-energy}
\end{align}
The local resonance spectrum is
\begin{align}
\omega_{Ln}
=L\Omega_c-i\left(n+\frac12\right)\lambda_c.
\label{eq:local-qnm}
\end{align}
For the convention $e^{-i\omega t}$, these resonances decay
at the rate $(n+\tfrac12)\lambda_c$. This is the eikonal limit of the WKB formula of~\cite{1985ApJ...291L..33S}.

For $\lambda_c^2<0$, if we define $\kappa_c=\sqrt{-\lambda_c^2}>0$, the radial equation becomes
\begin{align}
\left[-\frac{\dd^2}{\dd x^2}
+p_v^2\kappa_c^2x^2\right]X
=2p_v\mathcal E\,X.
\end{align}
Square-integrable radial profiles are Hermite functions with
Gaussian envelope $\exp(-p_v\kappa_c x^2/2)$, and their eigenvalues
give
\begin{align}
\mathcal E=\kappa_c\left(n+\frac12\right),\qquad
\omega_{Ln}
=L\Omega_c+\left(n+\frac12\right)\kappa_c.
\label{eq:local-stable}
\end{align}
This real spectrum describes oscillations localized around
the stable light ring within the quadratic approximation.

The Penrose limit holds $\omega_u$, $p_v$, $n$, and $N_\perp$
fixed while $\omega$, $m$, and $L$ scale as $\epsilon^{-2}$.
The corresponding profiles occupy a transverse neighbourhood
of physical width $O(\epsilon)=O(L^{-1/2})$.
Equations \eqref{eq:local-qnm} and \eqref{eq:local-stable}
therefore determine the leading orbital contribution and
the finite radial frequency shift in the local eikonal expansion.
Their relation to the global mode spectrum requires matching
to the exterior solution and its boundary conditions.
In particular, decay due to leakage from a potential well
is not captured by the local confining oscillator.

\subsection{Propagator, caustics and escape time}
\label{sec:penrose-local-propagator}

Having determined the local mode frequencies, we now examine how an initial perturbation profile evolves near the circular null ray. Allowing the profiles of Sec.~\ref{subsec:oscillators} to depend
on $u$ gives
$\Phi=e^{ip_vv}X(u,x)Y(u,y)$, with $p_v>0$ and $u=t$ on the
reference orbit. The radial and angular
evolution operators of Eq.~\eqref{eq:plane-operator} separate. In particular, the radial profile obeys\footnote{The arbitrary separation function $F(u)$ can be removed by redefining $X\mapsto e^{i\Theta(u)}X$ and $Y\mapsto e^{-i\Theta(u)}Y$, with $\Theta'(u)=F(u)$, leaving the product $XY$ unchanged.}
\begin{equation}
i\partial_u X
=\frac{1}{2p_v}
\left[-\partial_x^2-p_v^2\lambda_c^2x^2\right]X.
\label{eq:penrose-propagator-evolution}
\end{equation}
Its stationary solutions reproduce the radial oscillator equation of
Sec.~\ref{subsec:oscillators}, while its propagator determines the response to an arbitrary
initial radial profile:
\begin{equation}
X(u,x)=\int dx'\,K_{x}(\tau;x,x')X(u',x'),
\qquad \tau=u-u'>0.
\label{eq:penrose-profile-propagation}
\end{equation}
The quadratic potential admits an exact Gaussian kernel. Writing
\begin{equation}
K_{x}(\tau;x,x')
=\mathcal N(\tau)
\exp\!\left\{\frac{ip_v}{2}
\left[a(\tau)(x^2+x'^2)-2b(\tau)xx'\right]\right\},
\label{eq:penrose-kernel-ansatz}
\end{equation}
defines the phase coefficients $a,b$ and the amplitude $\mathcal N$.
Substitution into Eq.~\eqref{eq:penrose-propagator-evolution}, applied
to the kernel, and comparison of the constant and quadratic terms give
\begin{equation}
\dot a=\lambda_c^2-a^2=-b^2,
\qquad
\dot b=-ab,
\qquad
\frac{\dot{\mathcal N}}{\mathcal N}=-\frac a2,
\label{eq:penrose-kernel-coefficients}
\end{equation}
where dots denote derivatives with respect to $\tau$. At short times,
the kernel approaches free propagation, whose phase is
$p_v(x-x')^2/(2\tau)$ and amplitude is
$[p_v/(2\pi i\tau)]^{1/2}$. Hence
$a,b\sim\tau^{-1}$ and
$\mathcal N\sim[p_v/(2\pi i\tau)]^{1/2}$.
These conditions fix the solutions to
\begin{align}
a=\lambda_c\coth(\lambda_c\tau),\qquad
b=\frac{\lambda_c}{\sinh(\lambda_c\tau)},\qquad
\mathcal N
=\left[\frac{p_v\lambda_c}
{2\pi i\sinh(\lambda_c\tau)}\right]^{1/2}.
\label{eq:penrose-local-kernel}
\end{align}
Together with Eq.~\eqref{eq:penrose-kernel-ansatz}, these expressions
give the radial part of the standard plane-wave
propagator~\cite{Harte:2012uw}. The full transverse kernel is the
product of this radial factor and one harmonic-oscillator kernel for
each angular coordinate $y^I$.

For an unstable ring, $\lambda_c>0$, the radial kernel amplitude
therefore decreases as $e^{-\lambda_c\tau/2}$. This is the same rate
as the fundamental outgoing resonance of
Sec.~\ref{subsec:oscillators}~\cite{Fransen:2023eqj}. It expresses the spreading away from
the orbit: the transverse geodesic equation gives exponentially growing
radial separations, while the response at fixed $x$ decreases. For a
localized initial profile, Eq.~\eqref{eq:penrose-propagator-evolution}
conserves $\int |X|^2dx$ in the limiting geometry.

The angular kernels follow from the same calculation with
$\lambda_c$ replaced by $i\Omega_c$. Their denominators contain
$\sin(\Omega_c\tau)$, which vanishes at successive half orbital
periods. At these times, rays starting from the same angular position
meet again; these refocusing events are caustics. Their effect on the
wave follows directly from the angular spectrum already obtained in
Sec.~\ref{subsec:oscillators}. Each mode has frequency
$\Omega_c[N_\perp+(D-3)/2]$ and parity $(-1)^{N_\perp}$, so
\begin{equation}
Y\!\left(u+\frac{\pi}{\Omega_c},y\right)
=e^{-i\pi(D-3)/2}Y(u,-y).
\label{eq:penrose-angular-refocusing}
\end{equation}
A smooth profile is thus reproduced with its angular arguments reversed
and a phase change $-\pi(D-3)/2$. This also explains the singular angular
kernel at a caustic: its action is a finite reflection of the initial profile.
The phase change is $-\pi/2$ for each of the $D-3$ focused directions.
It affects interference between contributions that have crossed
different numbers of caustics. In $D=4$ this is the fourfold cycle of~\cite{Casals:2009zh,Dolan:2011fh,Zenginoglu:2012xe,Harte:2012uw}.
In general, the caustic phase returns to its initial value after four
crossings for even $D$, after two for $D\equiv1\pmod 4$, and after one for
$D\equiv3\pmod 4$.

At a stable ring, $\lambda_c^2=-\kappa_c^2$, the replacement
$\lambda_c=i\kappa_c$ converts the radial kernel into the same
harmonic-oscillator form. The radial profile then refocuses at half
periods $\pi/\kappa_c$, in agreement with the real confined spectrum
of Sec.~\ref{subsec:oscillators}. When radial and angular refocusing occur at the same time, their phase changes add.

Finally, the radial geodesic equation also estimates the duration of
localization near an unstable ring. For a generic packet whose initial
physical width is proportional to $L^{-1/2}$, the growing radial
separation makes its width proportional to
$L^{-1/2}e^{\lambda_c\tau}$. Equating this width to a fixed small
distance from the orbit gives
\begin{equation}
\lambda_c\tau_{\mathrm{esc}}=\frac12\log L+O(1).
\label{eq:penrose-packet-escape}
\end{equation}
This is a geometrical escape scale; control of the wave phase on this
growing time interval requires corrections beyond the quadratic limit.

\subsection{Beyond real light rings}
\label{sec:beyond}

For the graviton propagation metrics of Sec.~\ref{sec:sectors},
$h_A=r^2/c_A$, and $c_A$ can vanish or become negative outside the horizon.
We therefore allow $h^{-1}$ to vanish or change sign while remaining smooth.
The covariant metric~\eqref{eq:geff} is then singular where $h^{-1}=0$,
but the Hamiltonian~\eqref{eq:Hnull} is not, and $\sigma$ denotes the parameter of
the flow it generates.

Equations~\eqref{eq:stationary} still define stationary configurations. For
$V(r_c)<0$ and real $J$ they require imaginary $E$: the configuration belongs
to the complexified Hamiltonian system and is not a real null ray, while
$\Lambda_c^2$ in~\eqref{eq:Lambda} remains real. Since $E^2<0$, $\lambda_c^2$
in~\eqref{eq:lambda} has the sign opposite to $\Lambda_c^2$: a minimum with
$V(r_c)<0$ has $\lambda_c^2>0$ although it is confining, so the radial
character is set by the sign of $V''(r_c)$, not by that of $\lambda_c^2$.
At a stationary zero,
\begin{equation}
  V(r_c)=V'(r_c)=0,
  \label{eq:statzero}
\end{equation}
one has $h^{-1}(r_c)=0$: the inverse effective metric is degenerate in the
angular directions, which need not signal a horizon or a singularity of the
physical spacetime. Along a family of effective metrics, this is generically
where a region with $h^{-1}<0$ first appears.

The profile coefficients of the plane wave stay finite through $V(r_c)=0$ when
the affine normalization of Sec.~\ref{sec:circular} is used. For $E\neq0$, the
constant reparametrization $u=(E/f_c)\,U$, $v=(f_c/E)\,W$ puts~\eqref{eq:plane-wave}
in the form
\begin{equation}
  ds_{\mathrm P}^2 = 2\,dU\,dW + dx^2 + \delta_{IJ}dy^Idy^J
  + \left(\Lambda_c^2x^2 - B_c\,\delta_{IJ}y^Iy^J\right)dU^2,
  \qquad B_c=\frac{J^2V(r_c)^2}{f_c^2},
  \label{eq:pw-affine}
\end{equation}
and at fixed $J$ both coefficients are real for either sign of $V(r_c)$ and
finite at a stationary zero. What changes is $E^2=J^2V(r_c)$: for $V(r_c)<0$
the reference configuration is complex, so $U$ and $y^I$ are not real
coordinates on the effective geometry, and at $V(r_c)=0$ the identification of
$U$ with $t$ fails altogether. Physical frequencies are therefore read off in
the $u=t$ normalization.

The separation of Sec.~\ref{subsec:oscillators} is algebraic in $\Omega_c$ and
continues to $\Omega_c=i\sqrt{-V(r_c)}$. In terms of the physical
displacements, the angular Gaussian is unchanged, since to leading order
$p_v\Omega_c\,\delta_{IJ}y^Iy^J=m\,\delta_{IJ}z^Iz^J$, while the outgoing
radial factor $e^{ip_v\lambda_cx^2/2}$ of Sec.~\ref{subsec:oscillators} becomes
$\exp[-\tfrac{m}{2}\sqrt{V''(r_c)/(2f_cg_c)}\,(r-r_c)^2]$, which is
normalizable at a minimum. The outgoing condition thus continues into
normalizability, and~\eqref{eq:local-qnm}, derived for $\lambda_c^2>0$, gives at a
nondegenerate minimum with $V(r_c)<0$
\begin{equation}
  \omega_{Ln}
  = i\left[L\sqrt{-V(r_c)}-\left(n+\tfrac12\right)\lambda_c\right]
  + O(L^{-1}),
  \label{eq:growing}
\end{equation}
with $\lambda_c>0$ from~\eqref{eq:lambda}. The other branch,
$\Omega_c=-i\sqrt{-V(r_c)}$, gives the time-reversed modes $-\omega_{Ln}$. The
expansion requires $L|V(r_c)|\gg(n+\tfrac12)\sqrt{f_cg_cV''(r_c)/2}$, so it
degenerates as the minimum approaches a stationary zero.

The modes~\eqref{eq:growing} are localized at the minimum and grow at a rate
proportional to $L$. A mode analysis would read them as an instability, and
this is the form in which the eikonal instability of Lovelock black holes was
reported~\cite{Takahashi:2009dz,Konoplya:2008ix,Takahashi:2009xh,Takahashi:2010gz,Konoplya:2017lhs}.
Because the rate is unbounded in $L$, they are rather the signature of an
ill-posed initial-value problem~\cite{Reall:2014pwa}: at a minimum with $V(r_c)<0$,
$h^{-1}(r_c)<0$ and the effective metric is not Lorentzian. We return to this
in Sec.~\ref{sec:negwells}.

Near each light ring, real or continued, the high-frequency dynamics is thus
fixed by $\Omega_c$ and $\lambda_c$. We now derive these effective metrics for Lovelock gravity, where they differ from the spacetime metric.

\section{Gravitational perturbations of Lovelock black holes}
\label{sec:perturbations}

To determine the effective geometry seen by gravitational
perturbations, we expand the Lovelock action around a static
black-hole background. The two-derivative terms in the quadratic
action determine the propagation cones and the signs of the
kinetic energies. Rather than starting from the master equations~\cite{Kodama:2003jz,Takahashi:2010ye}, we read
the principal part of each sector directly from the quadratic action. This
separates, sector by sector, the sign of the kinetic term from the angular
characteristic speed, and shows that both are fixed by a single background
function and its first two derivatives. We first set up the background, then
derive the principal quadratic action, and treat the tensor, vector and scalar
sectors in turn.

\subsection{Lovelock theory}
\label{sec:Love}

In $D\ge5$ dimensions, where Lovelock gravity differs from general relativity, the action is
\begin{align}
S=\frac1{2\kappa_D^2}\int\dd^Dx\,\sqrt{-g}
\sum_{p=0}^{N}\alpha_p\mathcal L_p,
\qquad
N=\left\lfloor\frac{D-1}{2}\right\rfloor,
\label{eq:action}
\end{align}
where
\begin{align}
\mathcal L_p=\frac1{2^p}
\delta^{\mu_1\nu_1\cdots\mu_p\nu_p}
_{\rho_1\sigma_1\cdots\rho_p\sigma_p}
R_{\mu_1\nu_1}{}^{\rho_1\sigma_1}\cdots
R_{\mu_p\nu_p}{}^{\rho_p\sigma_p}.
\end{align}
Although the action contains higher powers of curvature, the
antisymmetric contraction keeps the metric field equations
second order~\cite{Lovelock:1971yv}.

Static solutions with $(D-2)$-dimensional sections of constant curvature
$k=0,\pm1$ take the form $f=k-r^2\psi(r)$~\cite{Zegers:2005vx,Deser:2005gr}. Without a
cosmological constant $f\to k$ at large $r$, so $k=0$ and $k=-1$ admit no
static exterior, and we set $k=1$,
\begin{equation}
  ds^2=-f(r)\,dt^2+\frac{dr^2}{f(r)}+r^2d\Omega_n^2,
  \qquad n=D-2,\qquad f(r)=1-r^2\psi(r).
  \label{eq:background}
\end{equation}
The radial equation integrates to the mass
relation~\cite{Maeda:2007uu,Cai:2008mh}
\begin{align}
M=\frac{(D-2)V_{D-2}}{2\kappa_D^2}\,
r^{D-1}W(\psi),
\end{align}
with
\begin{align}
W(\psi)
&=\sum_{p=0}^{N}\widetilde\alpha_p\psi^p
=\frac{\mu}{r^{D-1}},\qquad 
\widetilde\alpha_p
=\frac{(D-3)!}{(D-1-2p)!}\alpha_p,
\qquad
\mu=\frac{2\kappa_D^2M}{(D-2)V_{D-2}}.
\label{eq:W}
\end{align}
Here $V_{D-2}$ is the area of the unit sphere.
The polynomial $W$ contains the Lovelock couplings and determines
the background through an algebraic equation for $\psi(r)$.

Asymptotic flatness requires $\psi\to0$ at infinity and $W(0)=0$, and the
horizon condition gives $\psi(r_h)=r_h^{-2}>0$. For positive mass,
$W(\psi)=\mu/r^{D-1}>0$ at every finite radius while $W(0)=0$, so $\psi$
cannot vanish in the exterior and stays positive there. At large radius $W$ is
dominated by its lowest nonzero term, $W\simeq\tilde\alpha_p\psi^p$, so
$\tilde\alpha_p>0$ and $W_\psi>0$ there; subscripts on $W$ denote derivatives
with respect to $\psi$. Differentiating $W(\psi)=\mu/r^{D-1}$ gives
\begin{equation}
  W_\psi\,\psi'=-\frac{(D-1)\mu}{r^D},
  \label{LABEL-44}
\end{equation}
so a zero of $W_\psi$ at finite radius would make $\psi'$ diverge. Regularity
therefore gives $W_\psi>0$ and $\psi'<0$ throughout the exterior. The function
\begin{equation}
  T(r)=r^{D-3}\,W_\psi\big(\psi(r)\big),
  \label{eq:T}
\end{equation}
introduced in~\cite{Takahashi:2009dz,Takahashi:2010ye}, is thus positive in the
exterior. It controls all three graviton sectors, as shown next.

\subsection{Principal quadratic action}

Throughout, indices $a,b$ refer to the two-dimensional orbit space spanned by $(t,r)$, and $i,j$ to the sphere. We now write
\begin{align}
g_{\mu\nu}=\bar g_{\mu\nu}+h_{\mu\nu},
\end{align}
raising perturbation indices with the background metric.
For short-wavelength propagation, we retain the terms with
two derivatives of $h_{\mu\nu}$ in the linearized equations.
We denote equality at this order by $\doteq$.
The linearized curvature is
\begin{align}
\delta R_{\alpha\beta}{}^{\rho\sigma}
\doteq
-2\bar\nabla_{[\alpha}\bar\nabla^{[\rho}
h_{\beta]}{}^{\sigma]},
\end{align}
and the corresponding field equation takes the form
\begin{align}
\delta E^\mu{}_\nu
\doteq
-\frac12
\mathscr K^{\mu\alpha\beta}_{\nu\rho\sigma}
\delta R_{\alpha\beta}{}^{\rho\sigma}.
\label{eq:deltaE}
\end{align}
The tensor multiplying the linearized curvature is
\begin{align}
\mathscr K^{\mu\alpha\beta}_{\nu\rho\sigma}
=\sum_{p=1}^{N}\frac{p\alpha_p}{2^p}
\delta^{\mu\alpha\beta\mu_2\nu_2\cdots\mu_p\nu_p}
_{\nu\rho\sigma\rho_2\sigma_2\cdots\rho_p\sigma_p}
\bar R_{\mu_2\nu_2}{}^{\rho_2\sigma_2}\cdots
\bar R_{\mu_p\nu_p}{}^{\rho_p\sigma_p}.
\label{eq:Ktensor}
\end{align}
Thus the background curvature enters directly into the kinetic
operator of the perturbations through $\mathscr K$.

On a vacuum solution, the quadratic action can be written as
\begin{align}
S^{(2)}
=-\frac1{4\kappa_D^2}
\int\dd^Dx\,\sqrt{-\bar g}\,
h^\nu{}_\mu\,\delta E^\mu{}_\nu.
\end{align}
Substituting \eqref{eq:deltaE} and integrating by parts gives
\begin{align}
S_{\prin}^{(2)}
\doteq
\frac1{4\kappa_D^2}
\int\dd^Dx\,\sqrt{-\bar g}\,
\mathscr K^{\mu\alpha\beta}_{\nu\rho\sigma}
(\bar\nabla_\alpha h^\nu{}_\mu)
(\bar\nabla^\rho h_\beta{}^\sigma),
\label{eq:quadratic}
\end{align}
where boundary terms have been discarded.
Terms with fewer derivatives
on the perturbation do not affect the short-wavelength
propagation cones. We use \eqref{eq:quadratic} to obtain the
tensor, vector and scalar propagation operators directly
from the action.

For the background \eqref{eq:background}, the independent
curvature components are
\begin{align}
\bar R_{tr}{}^{tr}&=-\frac{f''}{2},\qquad
\bar R_{ti}{}^{tj}
=\bar R_{ri}{}^{rj}
=-\frac{f'}{2r}\delta_i^j,\qquad 
\bar R_{ij}{}^{kl}
=\psi\,\delta_{ij}^{kl}.
\end{align}
Spherical symmetry reduces \eqref{eq:Ktensor} to three radial coefficients
\begin{align}
\mathscr K^{aci}_{bdj}
=\mathcal K_1\delta^{ac}_{bd}\delta_j^i,\qquad 
\mathscr K^{aij}_{bkl}
=\mathcal K_2\delta_b^a\delta^{ij}_{kl},\qquad 
\mathscr K^{ijk}_{lmn}
=\mathcal K_3\delta^{ijk}_{lmn}.
\label{eq:K-components}
\end{align}
All the remaining components follow from antisymmetry in the three
upper and three lower indices. The coefficients are
\begin{align}
\mathcal{K}_1(r)
&=
\frac{1}{2}
\sum_{p=1}^{N}
p\alpha_p
\frac{(D-3)!}{(D-2p-1)!}
\psi^{p-1}\,,
\label{eq:KappaOne}\\
\mathcal{K}_2(r)
&=
\frac{1}{2}
\sum_{p=1}^{N}
p\alpha_p
\frac{(D-4)!}{(D-2p-2)!}
\psi^{p-1}
-
\frac{f'}{2r}
\sum_{p=2}^{N}
p(p-1)\alpha_p
\frac{(D-4)!}{(D-2p-1)!}
\psi^{p-2}\,,
\label{eq:KappaTwo}\\
\mathcal{K}_3(r)
&=
\frac{1}{2}
\sum_{p=1}^{N}
p\alpha_p
\frac{(D-5)!}{(D-2p-3)!}
\psi^{p-1}
-
\frac{f'}{r}
\sum_{p=2}^{N}
p(p-1)\alpha_p
\frac{(D-5)!}{(D-2p-2)!}
\psi^{p-2}
\nonumber\\
&\quad
-
\frac{f''}{2}
\sum_{p=2}^{N}
p(p-1)\alpha_p
\frac{(D-5)!}{(D-2p-1)!}
\psi^{p-2}
+
\frac{f'^2}{2r^2}
\sum_{p=3}^{N}
p(p-1)(p-2)\alpha_p
\frac{(D-5)!}{(D-2p-1)!}
\psi^{p-3}\,.
\label{eq:KappaThree}
\end{align}
Using $f=1-r^2\psi$ and the definition of $\tilde\alpha_p$ in~\eqref{eq:W},
they reduce to derivatives of the function $T$ of~\eqref{eq:T}
as
\begin{align}
\mathcal K_1
=\frac{T}{2r^{D-3}},
\qquad
\mathcal K_2
=\frac{T'}{2(D-3)r^{D-4}},
\qquad
\mathcal K_3
=\frac{T''}{2(D-3)(D-4)r^{D-5}}.
\label{eq:K-functions}
\end{align}
All dependence of the principal quadratic action on the
Lovelock couplings and background curvature is contained
in these three coefficients. The different gravitational
polarizations select different combinations of them,
determining their kinetic signs and their effective
propagation metrics.

\subsection{Tensor perturbations}

Tensor perturbations describe transverse, traceless deformations
of the angular geometry. They take the form 
\begin{align}
h_{ij}=r^2\Phi_T(t,r)\mathbb{T}_{ij},
\qquad h_{ab}=h_{ai}=0\,,
\end{align}
where $\mathbb{T}_{ij}$ are tensor harmonics
on the unit sphere~\cite{Kodama:2003jz}
\begin{align}
\hat\Delta\mathbb T_{ij}=-\gamma_t\mathbb T_{ij},\qquad 
\hat D^i\mathbb T_{ij}=0,\qquad 
\gamma^{ij}\mathbb T_{ij}=0,\qquad 
\gamma_t=\ell(\ell+n-1)-2,\qquad 
\ell\geq2.
\end{align}
In~\eqref{eq:quadratic}, the time and radial derivatives of this perturbation carry
the coefficient $\mathcal K_2$, while its angular gradients carry $\mathcal K_3$. For the angular contribution, integration
by parts and the transverse-traceless conditions give
\begin{align}
\delta^{imk}_{jnl}
(\hat D_m h_i{}^j)(\hat D^n h_k{}^l)
\doteq
-\hat D_kh_{ij}\hat D^kh^{ij}.
\end{align}
Angular curvature terms contribute at order $\ell^0$ and
do not affect the principal propagation operator.\\

\noindent After integrating over the sphere, the kinetic action becomes
\begin{align}
S_{\prin,T}^{(2)}
\doteq
\frac{\mathcal N_t}{4\kappa_D^2}
\int\dd t\,\dd r\,r^n\mathcal K_2
\left[
\frac{\dot\Phi_T^2}{f}
-f(\Phi_T')^2
-c_T\frac{\gamma_t}{r^2}\Phi_T^2
\right],
\label{eq:tensor-action}
\end{align}
where
\begin{align}
c_T=\frac{\mathcal K_3}{\mathcal K_2}
=\frac{rT''}{(D-4)T'},\qquad 
\mathcal N_t
=\int\dd^nz\,\sqrt\gamma\,
\mathbb T_{ij}\mathbb T^{ij}>0.
\label{eq:cT}
\end{align}
The common coefficient of the time and radial derivatives
preserves the background radial light cone. Angular
propagation is modified by $c_T$, which gives the squared
angular characteristic speed in a background orthonormal
frame. This agrees with the coefficient obtained from the
Lovelock tensor master equation \cite{Takahashi:2010ye}.

The radial kinetic weight is
\begin{align}
r^n\mathcal K_2
=\frac{r^2T'}{2(D-3)}.
\end{align}
Positive tensor kinetic energy therefore requires $T'>0$.
On this branch, positive angular gradient energy requires
$c_T>0$, or equivalently $T''>0$.
The action thus identifies separately the kinetic sign,
controlled by $T'$, and the angular propagation coefficient,
controlled by the ratio $T''/T'$.

\subsection{Vector perturbations}
\label{sec:vector}

We expand the vector sector in divergence-free harmonics on
the sphere~\cite{Kodama:2003jz},
\begin{align}
\hat D^i\mathbb V_i=0,\qquad
\hat\Delta\mathbb V_i=-\gamma_v\mathbb V_i,\qquad
\gamma_v=\ell(\ell+n-1)-1.
\end{align}
For the radiative modes, $\ell\geq2$, we choose the gauge in
which the vector part of $h_{ij}$ vanishes and write
\begin{align}
h_{ai}=rf_a(t,r)\mathbb V_i,\qquad
h_{ab}=h_{ij}=0.
\end{align}
The two components $f_t$ and $f_r$ contain a single propagating
wave amplitude, which we isolate below.\\

\noindent The factor of $r$ in the perturbation combines with the mixed
background connection,
\begin{align}
\bar\Gamma^i{}_{aj}
=\frac{D_ar}{r}\delta_j^i,
\qquad
\bar\nabla_a h_{bi}
=rD_af_b\mathbb V_i.
\end{align}
The time and radial derivatives then enter through the curl
\begin{align}
F_{ab}=D_af_b-D_bf_a.
\end{align}
In particular, their contribution to the quadratic action
can be written as
\begin{align}
2\mathcal K_1\mathbb V_i\mathbb V^i
\left[(D_af^a)^2-D_af_bD^af^b\right]
\doteq
-\mathcal K_1\mathbb V_i\mathbb V^i F_{ab}F^{ab}.
\end{align}
Thus $\mathcal K_1$ supplies the vector kinetic term.
Angular gradients instead carry $\mathcal K_2$ and contribute
\begin{align}
-\frac{\mathcal K_2}{r^2}f_af^a
(\hat D_i\mathbb V_j-\hat D_j\mathbb V_i)
(\hat D^i\mathbb V^j-\hat D^j\mathbb V^i).
\end{align}
At principal angular order, the harmonic integral of the
squared angular curl is $2\mathcal Q_v$, where
\begin{align}
\mathcal N_v
=\int\dd^nz\,\sqrt\gamma\,\mathbb V_i\mathbb V^i>0,
\qquad
\mathcal Q_v=\gamma_v\mathcal N_v.
\end{align}
Sphere-curvature contributions are of order $\ell^0$ and
are omitted from the principal action.

After integration over the sphere, the action becomes
\begin{align}
S_{\prin,V}^{(2)}
\doteq\frac1{2\kappa_D^2}\int\dd t\,\dd r
\left[
\mathcal{A}(\partial_tf_r-\partial_rf_t)^2
+\mathcal{B}\left(\frac{f_t^2}{f}-ff_r^2\right)
\right],
\end{align}
with
\begin{align}
\mathcal{A}=r^n\mathcal K_1\mathcal N_v
=\frac{rT}{2}\mathcal N_v,\qquad 
\mathcal{B}=r^{n-2}\mathcal K_2\mathcal Q_v
=\frac{T'}{2(D-3)}\mathcal Q_v.
\label{eq:vector-AB}
\end{align}
To extract the propagating amplitude, we introduce an
auxiliary field $\Psi$ through
\begin{align}
\mathcal{A}(\partial_tf_r-\partial_rf_t)^2
\ \longrightarrow\
2\Psi(\partial_tf_r-\partial_rf_t)-\frac{\Psi^2}{\mathcal{A}}.
\end{align}
Varying $\Psi$ gives
$\Psi=\mathcal{A}(\partial_tf_r-\partial_rf_t)$, so this replacement
leaves the dynamics unchanged. After integration by parts,
$f_t$ and $f_r$ appear without derivatives and can be
eliminated:
\begin{align}
f_t=-\frac{f}{\mathcal{B}}\Psi',\qquad
f_r=-\frac{\dot\Psi}{\mathcal{B}f}.
\label{eq:vector-constraints}
\end{align}
The resulting action for the single vector wave amplitude is
\begin{align}
S_{\prin,V}^{(2)}
&\doteq\frac{1}{2\kappa_D^2}
\int\dd t\,\dd r
\left[
\frac{\dot\Psi^2}{\mathcal{B}f}
-\frac{f}{\mathcal{B}}(\Psi')^2
-\frac{\Psi^2}{\mathcal{A}}
\right]
\nonumber\\
&=\frac{D-3}{\kappa_D^2\mathcal Q_v}
\int\dd t\,\dd r\,\frac1{T'}
\left[
\frac{\dot\Psi^2}{f}
-f(\Psi')^2
-c_V\frac{\gamma_v}{r^2}\Psi^2
\right],
\label{eq:vector-action}
\end{align}
where
\begin{align}
c_V=\frac{\mathcal K_2}{\mathcal K_1}
=\frac{rT'}{(D-3)T}.
\label{eq:cV}
\end{align}

The inverse kinetic weight $1/T'$ arises directly from
eliminating $f_t$ and $f_r$. Positive vector kinetic energy requires $T'>0$. Since $T>0$ throughout the
exterior, the angular gradient energy is then positive as well: the vector
sector is hyperbolic exactly when it is ghost-free.
As in the tensor sector, radial propagation follows the
background light cone, while $c_V$ gives the squared angular
characteristic speed in a background orthonormal frame.
The reduction assumes $T'\neq0$; at a zero of $T'$ the algebraic elimination used above is singular.

\subsection{Scalar perturbations}
\label{subsec:scalar}

Scalar perturbations couple changes in the angular volume
to perturbations of the $(t,r)$ metric. We expand them in
scalar harmonics on the unit sphere,
\begin{align}
\hat\Delta\mathbb S=-\gamma_s\mathbb S,
\qquad
\gamma_s=\ell(\ell+n-1).
\end{align}
For the radiative multipoles, $\ell\geq2$, we use the gauge
\cite{Kodama:2003jz}
\begin{align}
h_{ab}=F_{ab}(t,r)\mathbb S,\qquad
h_{ai}=0,\qquad
h_{ij}=2r^2H_L(t,r)\gamma_{ij}\mathbb S,
\end{align}
and write $F=g^{ab}F_{ab}$ for the trace of the orbit-space
perturbation. The amplitude $H_L$ measures the fractional
change of the angular scale.\\

\noindent Substituting this decomposition into \eqref{eq:quadratic}
gives
\begin{align}
S_{\prin,S}^{(2)}
\doteq\frac1{4\kappa_D^2}
\int\dd^2x\,\dd^nz\,\sqrt{-g_2}\sqrt\gamma\,r^n
\left(\mathcal L_1+\mathcal L_2+\mathcal L_3\right),
\end{align}
where $\mathcal L_1$, $\mathcal L_2$ and $\mathcal L_3$
collect the contributions proportional to the three background
curvature coefficients
\begin{align}
\mathcal L_1={}&
4n\mathcal K_1D_aH_L(D^aF-D_bF^{ab})\mathbb S^2
+\frac{\mathcal K_1}{r^2}(F^2-F_{ab}F^{ab})
\hat D_i\mathbb S\hat D^i\mathbb S,
\\
\mathcal L_2={}&
4n(n-1)\mathcal K_2D_aH_LD^aH_L\,\mathbb S^2
+\frac{4(n-1)\mathcal K_2}{r^2}H_LF
\hat D_i\mathbb S\hat D^i\mathbb S,
\\
\mathcal L_3={}&
\frac{4(n-1)(n-2)\mathcal K_3}{r^2}H_L^2
\hat D_i\mathbb S\hat D^i\mathbb S.
\label{eq:scalar-L123}
\end{align}
The amplitudes $F_{ab}$ have no independent kinetic term.
A contribution quadratic in $D_cF_{ab}$ would require three
orbit-space indices in the same antisymmetric block of
$\mathscr K$, and therefore vanishes in two dimensions.
After integration by parts, the mixed term in $\mathcal L_1$
contains $F_{ab}$ without derivatives. These amplitudes
can consequently be eliminated through their constraint
equations.\\

\noindent For a fixed harmonic, $\hat\Delta$ acts as $-\gamma_s$.
Writing $\square_2=D_aD^a$, the $F_{ab}$ equations become
\begin{align}
F_{ab}-g_{ab}F
\doteq{}&
2(n-1)\frac{\mathcal K_2}{\mathcal K_1}g_{ab}H_L
+\frac{2nr^2}{\gamma_s}
\left(D_aD_bH_L-g_{ab}\square_2H_L\right).
\label{eq:scalar-constraint}
\end{align}
The trace fixes $F$, and substitution gives
\begin{align}
F_{ab}
\doteq
\frac{2nr^2}{\gamma_s}D_aD_bH_L
-2(n-1)\frac{\mathcal K_2}{\mathcal K_1}g_{ab}H_L.
\label{eq:scalar-elimination}
\end{align}
Eliminating $F_{ab}$ leaves an action for $H_L$ alone.
The reduced scalar Lagrangian, denoted by
$\mathcal L_{\mathrm{red}}$, is
\begin{align}
\mathcal L_{\mathrm{red}}
={}&-4n(n-1)\mathcal K_2D_aH_LD^aH_L\,\mathbb S^2
+\frac{4(n-1)}{r^2}
\left[
(n-2)\mathcal K_3
-2(n-1)\frac{\mathcal K_2^2}{\mathcal K_1}
\right]
H_L^2\hat D_i\mathbb S\hat D^i\mathbb S
\nonumber\\
&+\frac{4n^2r^2\mathcal K_1}{\gamma_s}
\left[
(D_aD_bH_L)(D^aD^bH_L)
-(\square_2H_L)^2
\right]\mathbb S^2.
\label{eq:scalar-Lred}
\end{align}
The last line appears to introduce a four-derivative kinetic term, but it
does not. On the orbit space,
\begin{equation}
  (D_aD_bH_L)(D^aD^bH_L)-(\Box_2H_L)^2
  = D_a\!\left(D_bH_L\,D^aD^bH_L-D^aH_L\,\Box_2H_L\right)
  - R^{(2)}_{ab}\,D^aH_L\,D^bH_L ,
  \label{LABEL-86}
\end{equation}
where $R^{(2)}_{ab}$ is the Ricci tensor of the orbit space. After integration
by parts, the last line of~\eqref{eq:scalar-Lred} therefore contributes to the field
equation only terms with at most two derivatives of $H_L$, all carrying an
extra factor $1/\gamma_s$. It does not modify the principal scalar
propagation operator.\\

\noindent Integrating over the sphere, with harmonic normalization
\begin{align}
\mathcal N_s
=\int\dd^nz\,\sqrt\gamma\,\mathbb S^2>0,
\end{align}
we obtain
\begin{align}
S_{\prin,S}^{(2)}
&\doteq
\frac{n(n-1)\mathcal N_s}{\kappa_D^2}
\int\dd t\,\dd r\,r^n\mathcal K_2
\left[
\frac{\dot H_L^2}{f}
-f(H_L')^2
-\frac{c_S\gamma_s}{r^2}H_L^2
\right],
\label{eq:scalar-action}
\end{align}
where
\begin{align}
c_S
&=\frac{2(n-1)\mathcal K_2}{n\mathcal K_1}
-\frac{(n-2)\mathcal K_3}{n\mathcal K_2}=2\frac{D-3}{D-2}c_V-\frac{D-4}{D-2}c_T
=\frac{r(2T'^2-TT'')}{(D-2)TT'}.
\label{eq:cS}
\end{align}
The squared angular characteristic speed is $c_S$.
The kinetic weight is proportional to $r^2T'$, so positive
scalar kinetic energy requires $T'>0$. Since $T>0$, positive angular gradient energy additionally requires
\begin{align}
2T'^2-TT''>0.
\end{align}
This is the combination that controls the instability found in~\cite{Takahashi:2010gz}.
A regular scalar propagation metric requires $T'\neq0$.
The coefficient $c_S$ agrees with the angular propagation
coefficient in the scalar master equation~\cite{Takahashi:2010ye}. 

In all three sectors the radial principal part follows the background light
cone, and the squared angular characteristic speed is $c_A$, with $c_T$, $c_V$
and $c_S$ given by~\eqref{eq:cT}, \eqref{eq:cV} and~\eqref{eq:cS}.
The kinetic weights are proportional to $T'$ for tensor and scalar
perturbations and to $1/T'$ for vector perturbations, so all three sectors are
free of ghosts exactly when $T'>0$.

\section{Gravitational light rings and the photon sphere}
\label{sec:sectors}

We now apply the Penrose limit of Sec. \ref{sec:penrose} to the three effective metrics derived in Sec. \ref{sec:perturbations}. Sec. \ref{sec-4.1} constructs the plane wave seen by each polarization. Sec. \ref{sec:penrose-photon-convergence} shows that the vector sector controls the stability of the physical photon sphere and the focusing of nonradial null rays. Sec. \ref{sec:polarization} computes the splitting between polarizations produced by a single Lovelock correction.

\subsection{Penrose limit of the three sectors}
\label{sec-4.1}

At principal order, where only second derivatives of the amplitudes are kept, and after division by the nonzero kinetic coefficients, the three sectors obey
\begin{align}
\mathcal P_A\Psi_A
=
\left[
-\frac1f\partial_t^2
+f\partial_r^2
+\frac{c_A}{r^2}\gamma^{ij}\partial_i\partial_j
\right]\Psi_A
\doteq0,
\qquad A=T,V,S.
\label{eq:sector-operator}
\end{align}
The angular dependence is restored in $\Psi_A$.

The coefficients of this operator define the effective
geometry seen by each gravitational polarization:
\begin{align}
\dd s_A^2
=-f(r)\dd t^2+\frac{\dd r^2}{f(r)}
+h_A(r)\dd\Omega_{D-2}^2,
\qquad
h_A(r)=\frac{r^2}{c_A(r)}.
\label{eq:effective-metric}
\end{align}
This is the propagation metric of
Sec.~\ref{sec:penrose}, with $g=f$ and $h=h_A$.

The circular null rays of each sector are determined by
\begin{align}
V_A(r)=\frac{f(r)}{h_A(r)}
=\frac{f(r)c_A(r)}{r^2},
\qquad
V_A'(r_A)=0.
\label{eq:VA}
\end{align}
For a real light ring, $V_A(r_A)>0$, and the general
expressions of Sec.~\ref{sec:penrose} give
\begin{align}
\Omega_A^2&=V_A(r_A),\qquad 
\lambda_A^2
=-\frac{f_A^2}{2V_A(r_A)}V_A''(r_A),
\qquad f_A=f(r_A).
\label{eq:sector-coefficients}
\end{align}
The coefficients $\Omega_A$ and $\lambda_A$ are fixed by $f$ and $c_A$ on the black-hole background, so the plane wave retains the full Lovelock polynomial. This relies on the order of the two operations: we linearize on the black hole first and take the limit afterwards. Linearizing directly on a spacetime pp-wave would instead eliminate the principal contributions of order $p \geq 3$ through Lovelock antisymmetry. Moreover, the ray we follow need not be null in the physical metric. Using the scaling \eqref{eq:penrose-coordinates} around the circular ray at $r_A$, with $g_c = f_A$ and $h_c = h_A(r_A)$, the principal operator becomes
\begin{align}
\lim_{\epsilon\to0}\epsilon^2\mathcal P_A
={}&2\partial_u\partial_v+\partial_x^2
+\delta^{IJ}\partial_{y^I}\partial_{y^J}
-\left(
\lambda_A^2x^2-\Omega_A^2\delta_{IJ}y^Iy^J
\right)\partial_v^2
=\Box_{\mathrm P,A}.
\label{eq:sector-limit}
\end{align}
Keeping only the principal part loses nothing in the limit. Under the scaling,
zeroth-order terms are suppressed by $\epsilon^2$ and first derivatives along
$r$ or the transverse angles by $\epsilon$. Only first derivatives along $t$ or
$\phi$, which scale as $\epsilon^{-2}\partial_v$, could survive, and they are
absent because the background is invariant under $t\to-t$ and $\phi\to-\phi$.
The limit is therefore the full wave operator of the plane wave, which in
Brinkmann coordinates has no first-derivative terms. The limiting amplitude $\Psi_A^P$ satisfies
\begin{align}
\Box_{\mathrm P,A}\Psi_A^{\mathrm P}=0.
\label{eq:sector-plane-equation}
\end{align}
The oscillator analysis of
Sec.~\ref{subsec:oscillators} thus applies to each
gravitational polarization through its own light-ring
coefficients $\Omega_A$ and $\lambda_A^2$.

\subsection{Photon trapping and null convergence}
\label{sec:penrose-photon-convergence}

Interestingly, the vector characteristic coefficient $c_V$ also controls the radial instability
of the physical photon sphere. For a regular, asymptotically flat
exterior with positive mass, $T,T'>0$, and a nonextremal outer horizon, with $V_\gamma=f/r^2$, the background equation gives
\begin{equation}
\mathcal F(r)\equiv rf'-2f
=-2-r^3\psi'
=\frac{(D-1)\mu}{T(r)}-2,
\qquad
V_\gamma'=\frac{\mathcal F}{r^3}.
\label{eq:penrose-photon-F}
\end{equation}
Since $\mathcal F'=-(D-1)\mu T'/T^2<0$, this function decreases
strictly from $\mathcal F(r_h)=r_hf'(r_h)>0$ to
$\mathcal F(\infty)=-2$. It therefore has exactly one zero,
corresponding to a unique physical photon sphere at $r=r_\gamma$,
where
$T(r_\gamma)=(D-1)\mu/2$.

At this radius, $\mathcal F'=-2T'/T$. The orbital frequency
and radial Lyapunov exponent consequently satisfy
\begin{equation}
\frac{\lambda_\gamma^2}{\Omega_\gamma^2}
=-\frac{r_\gamma}{2}\mathcal F'(r_\gamma)
=\frac{r_\gamma T'(r_\gamma)}{T(r_\gamma)}
=(D-3)c_V(r_\gamma)>0.
\label{eq:penrose-photon-vector-tide}
\end{equation}
The physical photon sphere is therefore unstable, with $c_V(r_\gamma)$
fixing its radial instability rate relative to its orbital frequency. It also shows that a stable physical photon sphere
can exist only where $c_V<0$, and hence where the vector sector loses
hyperbolicity. 

The coefficient $c_V$ also controls null focusing. Considering an affinely parametrized null geodesic of the physical metric, with \(k^\mu\) the tangent vector and $J$ the conserved angular momentum, we obtain
\begin{align}
R_{\mu\nu}k^\mu k^\nu&=
R_t^t\left[-f\left(k^t\right)^2+\frac{\left(k^r\right)^2}{f}\right]+R^\phi{ }_\phi \frac{J^2}{r^2} =
\frac{J^2}{2 r^2}\left[f^{\prime \prime}+\frac{D-4}{r} f^{\prime}+\frac{2(D-3)}{r^2}(1-f)\right]\\
&=
-\frac{J^2}{2}\left(\psi^{\prime \prime}+\frac{D}{r} \psi^{\prime}\right)=\frac{J^2}{2} \frac{W_{\psi \psi}}{W_\psi}\left(\psi^{\prime}\right)^2=-\frac{J^2}{2}\psi'\frac{D-3}{r}(1-c_V)
\label{eq:penrose-null-Ricci-polynomial}
\end{align}
Radial rays have $J=0$ and saturate the null convergence condition. For nonradial
rays, since $\psi' < 0$ (Sec. \ref{sec:Love}), the sign is that of $1-c_V$. This establishes the equivalence
\begin{equation}
R_{\mu\nu}k^\mu k^\nu\ge0\ \text{for all physical null }k
\quad\Longleftrightarrow\quad c_V\le1.
\label{eq:penrose-convergence-subluminality}
\end{equation}
Vector superluminality therefore coincides with negative null Ricci
curvature in nonradial directions, whose contribution to the
Raychaudhuri equation is defocusing. 
With $\kappa_\gamma=f'(r_\gamma)/2=r_\gamma\Omega_\gamma^2$ the generalized surface gravity at the photon sphere, null convergence there is equivalent to $r_\gamma\lambda_\gamma^2\leq(D-3)\kappa_\gamma$, the Lovelock analogue of the bound $r_\gamma\lambda_\gamma^2\leq\kappa_\gamma$ obtained in four-dimensional Einstein gravity under the dominant energy condition~\cite{Gallo:2024wju}.

\subsection{Polarization splitting}
\label{sec:polarization}

By Eq.~\eqref{eq:VA}, $V_A=c_A V_\gamma$, so the effective light rings differ from the photon sphere only through the angular speeds. When these are close to unity, the splitting follows from first-order perturbation theory. Writing $c_A=1+\eta_A$ and expanding $V_A'(r_A)=0$ and Eq.~\eqref{eq:sector-coefficients} about $r_\gamma$ to first order in the couplings gives
\begin{equation}
\frac{\Omega_A}{\Omega_\gamma}=1+\frac{\eta_A}{2}\,,\qquad
\frac{\lambda_A}{\lambda_\gamma}=1-\frac{r^2\eta_A''+D\,r\,\eta_A'}{4(D-1)}\,,
\label{eq:split}
\end{equation}
evaluated at $r_\gamma$. The second relation uses the Schwarzschild--Tangherlini values of $f$ and $V_\gamma$ at the photon sphere, which suffice at this order. The orbital frequency follows the angular speed at the photon sphere, whereas the Lyapunov exponent responds only to its radial variation, which displaces the ring and changes the curvature of the potential. The combination in the second relation vanishes for $\eta_A$ constant and for $\eta_A\propto r^{1-D}$.

For a single correction, $W=\psi+\tilde\alpha_p\psi^p$ with $2\le p\le N$, Eq.~\eqref{eq:T} gives $T=r^{D-3}(1+p\,\tilde\alpha_p\psi^{p-1})$. To first order in $\tilde\alpha_p$, Eqs.~\eqref{eq:cT}, \eqref{eq:cV} and~\eqref{eq:cS} then give
\begin{equation}
c_A=1+b_A\,\tilde\alpha_p\psi^{p-1},\qquad
b_T=\frac{pQ(Q-d)}{d(d-1)}\,,\quad
b_V=-\frac{pQ}{d}\,,\quad
b_S=-\frac{pQ(Q+d)}{d(d+1)}\,,
\label{eq:bA}
\end{equation}
with $d=D-3$ and $Q=(p-1)(D-1)$. Since $\psi\propto r^{1-D}$ at zeroth order, $\eta_A\propto r^{-Q}$, and Eq.~\eqref{eq:split} becomes
\begin{equation}
\frac{\Omega_A}{\Omega_\gamma}=1+\frac{b_A}{2}\,\epsilon_p\,,\qquad
\frac{\lambda_A}{\lambda_\gamma}=1-\frac{(D-1)(p-1)(p-2)}{4}\,b_A\,\epsilon_p\,,
\label{eq:split-p}
\end{equation}
where $\epsilon_p=\tilde\alpha_p\,\psi(r_\gamma)^{p-1}$ and, at this order, $\psi(r_\gamma)=2/[(D-1)r_\gamma^2]$. The expansion therefore requires a photon sphere large compared with the coupling length $|\tilde\alpha_p|^{1/(2p-2)}$.

Every Lovelock correction thus splits the oscillation frequencies of the three polarizations from $\Omega_\gamma$. For every polarization, the relative shift of the damping rate is $-(D-1)(p-1)(p-2)/2$ times that of the frequency. This ratio vanishes only for $p=2$, because the Gauss--Bonnet profile $\eta_A\propto\psi\propto r^{1-D}$ drops out of the second relation in Eq.~\eqref{eq:split}. The first-order degeneracy of the damping rates discussed in~\cite{Konoplya:2017wot,Chowdhury:2024uzd} is therefore special to Gauss--Bonnet gravity: at this order, the damping splitting comes entirely from the terms with $p\ge 3$. Since $b_T>0>b_V>b_S$, a positive coupling raises the tensor frequency above $\Omega_\gamma$ and lowers the vector and scalar ones, the scalar most; for $p\ge 3$ it also lowers the tensor damping rate and raises the vector and scalar ones.

\section{Counting effective light rings}
\label{sec:revised-light-rings}

The no-ghost condition $T'>0$, together with $T>0$, guarantees $c_V>0$ but does not determine the signs of $c_T$ and $c_S$. The effective potential could therefore be positive or negative. At the horizon
\begin{equation}
V_A(r_h)=0,\qquad
V_A'(r_h)=\frac{f'(r_h)c_A(r_h)}{r_h^2}.
\label{eq:revised-inner-slope}
\end{equation}
At infinity, the coefficients $c_A$ are controlled by the lowest nonzero Lovelock order $p$ with $W(\psi)\sim\tilde\alpha_p\psi^p$. For $D > 2p+1$ they tend to
\begin{equation}
c_{T,\infty}=\frac{D-1-3p}{p(D-4)},\qquad
c_{V,\infty}=\frac{D-1-2p}{p(D-3)}> 0,\qquad
c_{S,\infty}=\frac{D-1-p}{p(D-2)}>0.
\label{eq:revised-asymptotic-speeds}
\end{equation}
Thus, even in an asymptotically flat spacetime, perturbations need not propagate at the speed of light in the angular directions; they do so only when the Einstein term is present, $p=1$. Requiring the quantities \eqref{eq:revised-asymptotic-speeds} to be nonnegative bounds the lowest Lovelock order by $(D-1)/3$. For example, pure GB gravity in $D=6$ would give $c_{T,\infty}<0$. Therefore, a safe dimension is
\begin{align}
    D\geq 3p+1\,,
\end{align}
as in \cite{Gannouji:2013eka,Gannouji:2019gnb}.
The equality case $D=3p+1$ requires a subleading asymptotic term, since
$c_{T,\infty}=0$. Let $p\ge2$ be the lowest nonzero Lovelock order and
$p+s$, with $s\ge1$, the next nonzero order:
\begin{equation}
W=\widetilde\alpha_p\psi^p
  +\widetilde\alpha_{p+s}\psi^{p+s}+o(\psi^{p+s}),
\qquad \widetilde\alpha_p>0.
\label{eq:add-marginal-polynomial}
\end{equation}
The mass relation gives $\psi\sim A r^{-3}$, where
$A=(\mu/\widetilde\alpha_p)^{1/p}$. Keeping its first correction in
$T=r^{D-3}W_\psi$ yields
\begin{equation}
T=C_0 r\left[
1+\frac{s+1}{p}
\frac{\widetilde\alpha_{p+s}}{\widetilde\alpha_p}
A^s r^{-3s}+o(r^{-3s})\right],
\qquad C_0=p\widetilde\alpha_p A^{p-1}>0.
\label{eq:add-marginal-T}
\end{equation}
The leading term is linear in $r$, so the first correction determines the
sign of $T''$ and hence of the tensor coefficient
\begin{equation}
c_T=
\frac{s(s+1)(3s-1)}{p(p-1)}
\frac{\widetilde\alpha_{p+s}}{\widetilde\alpha_p}\,
\psi^s+o(\psi^s).
\label{eq:add-marginal-tensor}
\end{equation}
Thus asymptotic tensor hyperbolicity requires
$\widetilde\alpha_{p+s}>0$. In that case $V_T$ has a positive decreasing
tail proportional to $r^{-2-3s}$, which supplies the outer slope needed
below even though $c_{T,\infty}=0$. A negative next coefficient instead
makes $c_T<0$ at sufficiently large radius. For an exact monomial
$W=\widetilde\alpha_p\psi^p$, one has $T=C_0r$ and $c_T\equiv0$;
the tensor angular principal part is then degenerate.

\begin{figure}[H]
    \centering
    \includegraphics[width=0.95\linewidth]{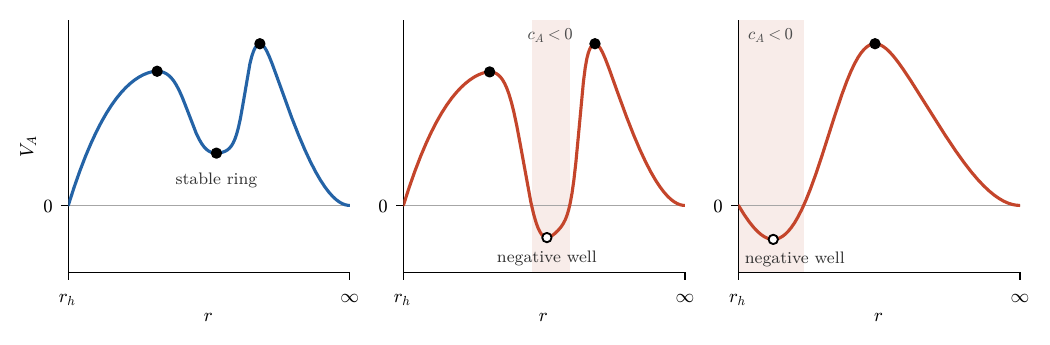}
    \caption{Schematic effective potentials $V_A$, which vanish at the horizon and at infinity. Filled dots mark light rings, open dots negative minima, and shading the regions where $c_A<0$. The parity is fixed by the sign of $V_A'(r_h)=f'(r_h)\,c_A(r_h)/r_h^2$.}
    \label{fig:V_A}
\end{figure}

On a ghost-free branch, $c_A$ and $V_A$ are smooth, $V_A$ vanishes at the
horizon, and it has a positive, decreasing asymptotic tail, with
$V_A\sim c_{A,\infty}/r^2$ when $c_{A,\infty}>0$. If $c_A(r_h)>0$, then
$V_A'(r_h)>0$, so any finite sequence of nondegenerate stationary points begins
and ends with a maximum, with maxima and minima alternating between them, and
the number of effective light rings is odd:
\begin{equation}
N_A^{\mathrm{max}}=N_A^{\mathrm{min}}+1,\qquad
N_A=2N_A^{\mathrm{min}}+1.
\label{eq:revised-count}
\end{equation}
If instead $c_A(r_h)<0$, the sequence begins with a negative minimum and the number is even.\footnote{The count includes all stationary points of $V_A$; those with $V_A<0$ do not correspond to real light rings.} Under these boundary conditions, an odd number of extrema is therefore necessary for a hyperbolic exterior. This condition is not sufficient, since it does not exclude $c_A<0$ at intermediate radii, as illustrated in Figure~\ref{fig:V_A}.
Following Sec.~\ref{subsec:oscillators}, each positive maximum of $V_A$ is an unstable effective
light ring, whose resonances are damped, and each positive minimum is a stable
light ring, which supports trapped modes with real frequencies at quadratic
order. When $c_A>0$ throughout the exterior, no eikonal mode therefore grows.
A negative minimum instead produces the growth $\propto L$ of Sec.~\ref{sec:negwells}.

\subsection{Merger of effective light rings}
\label{sec:merger}

A generic merger of a stable and an unstable effective light ring occurs where $V_A'=V_A''=0$, $V_A'''\ne0$, and $V_A=V_d>0$. The quadratic radial term vanishes there, so the oscillator approximation becomes nonuniform near the merger. With a suitable orientation of the local tortoise displacement $x$ and the parameter $\delta$, the potential takes the form
\begin{equation}
V_A=V_d+v_d\delta-a\delta x+\frac{b}{3}x^3
+O(\delta^2,\delta x^2,x^4),
\qquad a,b>0.
\label{eq:merger-normal-form}
\end{equation}
Here $\delta=0$ denotes the merger, $v_d=(\partial_\delta V_A)_d$, $a=-(\partial_\delta\partial_xV_A)_d$, and $b=\tfrac12(\partial_x^3V_A)_d$. For $\delta>0$, the maximum $(x_-)$ and minimum $(x_+)$ lie at
\begin{equation}
x_\pm=\pm\sqrt{\frac{a\delta}{b}}+O(\delta),
\qquad
\lambda_{\mathrm{max}}\sim\kappa_{\mathrm{min}}
\sim\frac{(ab\delta)^{1/4}}{\sqrt{V_d}}.
\label{eq:merger-geometric-scales}
\end{equation}
Their separation therefore scales as $\delta^{1/2}$, while both radial rates vanish as $\delta^{1/4}$.

The wave dynamics near the merger is resolved by
\[
x=b^{-1/5}L^{-2/5}y,
\qquad
\zeta=ab^{-3/5}L^{4/5}\delta.
\]
The leading radial equation becomes
\begin{equation}
\left[-\frac{d^2}{dy^2}+\frac{y^3}{3}-\zeta y\right]\chi
=\varepsilon\chi,
\qquad
\varepsilon=
\frac{\omega^2-L^2(V_d+v_d\delta)}
{b^{2/5}L^{4/5}}.
\label{eq:merger-cubic-equation}
\end{equation}
Thus the separate quadratic approximations fail within a parameter interval $\delta=O(L^{-4/5})$, where the cubic equation governs the transition.

When one side opens into an escape region and the other remains bounded by a higher potential barrier, the local boundary conditions are outgoing on the open side and evanescent towards the barrier. At the merger, $\zeta=0$, the corresponding cubic resonances $\varepsilon_n$ yield
\begin{equation}
\omega_{Ln}
=L\sqrt{V_d}
+\frac{b^{2/5}}{2\sqrt{V_d}}\,
\varepsilon_nL^{-1/5}
+o(L^{-1/5}),
\qquad
\operatorname{Im}\varepsilon_n<0.
\label{eq:merger-frequency}
\end{equation}
The leading damping at the merger therefore scales as $L^{-1/5}$. This contribution is absent from the quadratic Penrose approximation, whose radial curvature vanishes at the merger.

\section{Loss of hyperbolicity}
\label{sec:hyperbolicity}

The linearized gravitational equations are hyperbolic in the exterior when the effective metrics of all three polarizations are Lorentzian there, that is, when $c_T$, $c_V$ and $c_S$ are finite and positive. We first show how a failure of this condition appears in a mode analysis, and then identify three generic situations that force it: a zero of $T'$ in the exterior, a positive heat capacity or a turning point of the temperature, and an extremal or near-extremal horizon.

\subsection{Negative wells and growth \texorpdfstring{$\propto L$}{proportional to L}}
\label{sec:negwells}

A negative squared angular speed, $c_A<0$, leads to growing modes. Indeed, near a nondegenerate minimum with $V_A(r_m)<0$,
Eq.~\eqref{eq:growing} gives
\begin{equation}
  \omega_{\mathrm grow}
  = i\left[L\sqrt{-V_A(r_m)}-\left(n+\tfrac12\right)\lambda_A\right]
  + O(L^{-1}),
  \qquad
  \lambda_A^2=-\frac{f^2V_A''}{2V_A}\bigg|_{r_m}>0 .
\end{equation}
The growth rate is therefore unbounded as $L\to\infty$. Such growth is not an ordinary instability: it signals a loss of hyperbolicity, caused by the change of signature of the effective metric, $c_A<0$, first identified in \cite{Reall:2014pwa}.

\subsection{Zeros of \texorpdfstring{$T'$}{T'}}
\label{sec:Tprime-zeros}

The reductions of Sec.~\ref{sec:perturbations} assume $T'\neq0$. Since $W$ is a
polynomial and $W_\psi>0$ throughout the exterior, the mass relation~\eqref{eq:W} makes
$\psi(r)$, and hence $T(r)$, analytic there. At large radius $T\propto r^\sigma$, with
$\sigma=(D-1)/p-2>0$ and $p$ the lowest nonzero order, so $T'>0$ asymptotically. A zero
$r_0$ of $T'$ in the exterior is therefore isolated and of finite order $q\geq1$, with
\begin{equation}
\frac{T''}{T'}=\frac{q}{r-r_0}+O(1).
\label{eq:Tprime-zero}
\end{equation}
The tensor coefficient~\eqref{eq:cT} inherits this pole, while the vector
coefficient~\eqref{eq:cV} stays finite. The relation~\eqref{eq:cS}, written as
\begin{equation}
(D-4)\,c_T+(D-2)\,c_S=2(D-3)\,c_V,
\label{eq:cT-cS-cV}
\end{equation}
then forces the scalar coefficient to diverge with the opposite sign:
\begin{equation}
c_T=\frac{q\,r_0}{(D-4)(r-r_0)}+O(1),\qquad
c_S=-\frac{q\,r_0}{(D-2)(r-r_0)}+O(1).
\label{eq:Tprime-poles}
\end{equation}
Immediately outside $r_0$ the scalar coefficient is negative, and immediately inside the
tensor coefficient is negative, so hyperbolicity fails on both sides. The signs are fixed
by $q/(r-r_0)$ alone and hold for every order, including an even-order zero at which $T'$
touches zero without changing sign. In terms of the effective
metrics~\eqref{eq:effective-metric}, $h_T$ and $h_S$ vanish linearly at $r_0$ with opposite
slopes, so each changes signature there, and $V_T$ and $V_S$ have simple poles of
opposite sign.

At $r_0$ itself, the tensor and scalar kinetic weights, proportional to $r^2T'$, vanish,
while the vector weight $1/T'$ diverges and the elimination of $f_t$ and $f_r$ in
Sec.~\ref{sec:vector} becomes singular. The vector coefficient vanishes as
$c_V=O\big((r-r_0)^q\big)$ and changes sign with $T'$ when $q$ is odd. For $q\geq2$,
$r_0$ is a stationary zero of $V_V$ in the sense of~\eqref{eq:statzero}.

Since $T'>0$ at large radius, any exterior region where the no-ghost condition fails is
bounded from outside by a zero of $T'$, and the scalar sector is not hyperbolic just
outside that zero. An exterior in which the tensor and scalar sectors are hyperbolic is
therefore automatically ghost-free. The same expansion applies at a nonextremal horizon
with $T'_h=0$, where $c_S<0$ immediately outside $r_h$. This agrees with
Sec.~\ref{sec:add-hyperbolicity-heat-capacity}: $T'_h=0$ gives
$(d\kappa_h/dr_h)_{\tilde\alpha_j}=\kappa_h/r_h>0$ in~\eqref{eq:add-thermal-derivatives}, hence a positive
heat capacity, which requires $c_S<0$ somewhere outside the horizon.

\subsection{Hyperbolicity and heat capacity}
\label{sec:add-hyperbolicity-heat-capacity}

The scalar combination $2T'^2-TT''$, which controls the short-wavelength
instability~\cite{Takahashi:2010gz}, also constrains the
response of the Hawking temperature to the horizon radius. We keep the
Lovelock couplings fixed and consider a nonextremal outer horizon. The
mass relation and the standard horizon temperature
$\mathcal{T}_H=\kappa_h/(2\pi)$ give~\cite{Cai:2003kt}
\begin{equation}
\mu(r_h)=r_h^{D-1}W(r_h^{-2}),
\qquad
\kappa_h=-\frac1{r_h}
+\frac{D-1}{2}\,r_h\frac{W_h}{W_{\psi,h}}.
\label{eq:add-thermal-horizon}
\end{equation}
Here $W_h=W(r_h^{-2})$ and ${T}_{h}=T(r_h)$. Their derivatives along the
horizon family satisfy
\begin{equation}
\left.\frac{d\mu}{dr_h}\right|_{\tilde{\alpha}_j}
=2\kappa_h T_h>0,
\qquad
\left.\frac{d\kappa_h}{dr_h}\right|_{\tilde{\alpha}_j}
=\frac{\kappa_h}{r_h}-\frac{T'_h}{r_hT_h}.
\label{eq:add-thermal-derivatives}
\end{equation}
The prime on $T'_h$ is a radial derivative on a fixed background, whereas
$d/dr_h$ varies the mass with the couplings held fixed. This distinction
allows the temperature response to be related to a quantity defined
throughout the exterior
\begin{equation}
\mathcal J(r)=\frac{\psi}{T}
\left[\frac{rf'}{2(1-f)}-\frac{rT'}T\right].
\label{eq:add-thermal-J}
\end{equation}
Using $r\psi'=-(D-1)W/W_\psi$ and the scalar coefficient, its radial
derivative reduces to
\begin{equation}
\mathcal J'=(D-2)\frac{\psi T'}{T^2}\,c_S.
\label{eq:add-thermal-J-prime}
\end{equation}
Indeed, the dimensionless slopes $a=rf'/[2(1-f)]$ and $b=rT'/T$
make the cancellation explicit; the background relation gives
$ra'=(a+1)(2a-b)$, while the scalar coefficient gives
$rb'=b[b+1-(D-2)c_S]$. Since
$r[\log(\psi/T)]'=-(2a+b+2)$, the terms proportional to $a-b$ cancel
in the derivative of~\eqref{eq:add-thermal-J}.

Asymptotic flatness fixes the integration constant. If $p$ is the lowest
nonzero order of $W$, then $\psi\propto r^{-\sigma-2}$ and
$T\propto r^\sigma$, with $\sigma=(D-1)/p-2>0$. Consequently
$\mathcal J=O(r^{-2\sigma-2})\to0$, including when the Einstein term
is absent. At the horizon, $\psi_h=r_h^{-2}$ and
Eq.~\eqref{eq:add-thermal-derivatives} give
$\mathcal J(r_h)=T_h^{-1}(d\kappa_h/dr_h)_{\tilde\alpha_j}$.
Integration of~\eqref{eq:add-thermal-J-prime} therefore yields the exact
relation
\begin{equation}
\left.\frac{d\kappa_h}{dr_h}\right|_{\tilde\alpha_j}
=-(D-2){T}_h\int_{r_h}^{\infty}
\frac{\psi(r)\,T'(r)\,c_S(r)}{T(r)^2}\,dr.
\label{eq:add-thermal-sum-rule}
\end{equation}
On a regular ghost-free branch, $T,T'>0$. If $c_S>0$ throughout the
exterior, the integral is strictly positive, so the Hawking temperature
decreases with $r_h$ while the mass increases. The heat capacity must
therefore satisfy
\begin{equation}
C_{\tilde\alpha_j}
\equiv\left.\frac{dM}{d\mathcal{T}_H}\right|_{\tilde\alpha_j}
=2\pi\,
\frac{(dM/dr_h)_{\tilde\alpha_j}}
     {(d\kappa_h/dr_h)_{\tilde\alpha_j}}<0.
\label{eq:add-negative-heat-capacity}
\end{equation}
Positive heat capacity on a regular ghost-free branch therefore
requires $c_S<0$ somewhere outside the horizon. The same obstruction
occurs at a temperature turning point: the integral
in~\eqref{eq:add-thermal-sum-rule} vanishes, so its positive asymptotic
contribution must be cancelled by $c_S<0$ at a finite exterior radius.
In both cases, the gravitational equations lose hyperbolicity in the
exterior.

\subsection{Extremal and near-extremal outer horizons}
\label{sec:revised-extremal}

Lovelock terms of third order or higher can support extremal black holes without charge or rotation. The degeneracy of the horizon, however, forces a loss of hyperbolicity in the gravitational exterior. This follows from the background identity
\begin{equation}
f''=\bigl[1-(D-3)c_V\bigr]\frac{f'}r
       -2(D-3)c_V\psi,
\label{eq:revised-background-identity}
\end{equation}
obtained from \eqref{eq:W}, \eqref{eq:T} and \eqref{eq:cV}.

At a double outer horizon, $f=f'=0$ and $f''(r_h)>0$, so this identity becomes
\begin{equation}
c_V(r_h)=-\frac{r_h^2f''(r_h)}{2(D-3)}<0.
\label{eq:revised-double-horizon}
\end{equation}
By continuity, $c_V$ is also negative immediately outside the horizon, where the gravitational equations therefore fail to be hyperbolic.

This obstruction persists near extremality. At a nonextremal outer horizon, the same identity gives
\begin{equation}
c_V(r_h)=
\frac{2\kappa_h r_h-r_h^2f''(r_h)}
     {2(D-3)(1+\kappa_h r_h)},
\qquad \kappa_h=\frac{f'(r_h)}2.
\label{eq:revised-near-extremal}
\end{equation}
Along a smooth family approaching a double horizon at a finite radius $r_e>0$, $\kappa_h\to0^+$ while $f''(r_h)\to f''(r_e)>0$. The numerator thus becomes negative before extremality is reached. Every sufficiently near-extremal member consequently has $c_V<0$ just outside its horizon.

Higher-order degeneracies lead to the same conclusion, even though $c_V$ may vanish at the limiting horizon itself. Indeed, for $f=b_h(r-r_h)^q[1+O(r-r_h)]$, with $b_h>0$ and $q\ge2$,
\begin{equation}
c_V=-\frac{b_h q(q-1)r_h^2}{2(D-3)}
       (r-r_h)^{q-2}[1+O(r-r_h)]<0
\label{eq:revised-higher-horizon}
\end{equation}
immediately outside the horizon. Its strict negativity at a fixed exterior radius persists under small smooth deformations.

Thus, no smooth family of regular, static, spherical, asymptotically flat vacuum Lovelock black holes with everywhere hyperbolic exteriors can approach a finite-radius, finite-order degenerate outer horizon.

\section{Example: cubic Lovelock gravity in seven dimensions}
\label{sec:example}

\begin{figure}[t]
  \centering
  \includegraphics[width=\textwidth]{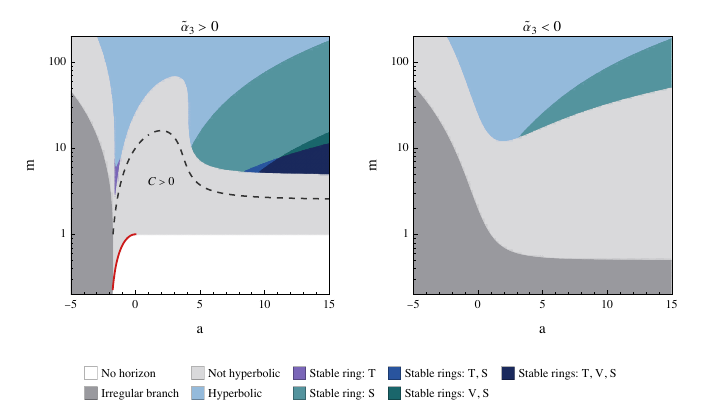}
  \caption{Black holes of cubic Lovelock gravity in $D=7$, for
  $\tilde\alpha_3>0$ (left) and $\tilde\alpha_3<0$ (right), with $a$ and $m$
  defined in~\eqref{eq:am}. A black hole is not hyperbolic as soon as one sector
  fails. In the hyperbolic region, the darker shades mark stable effective light
  rings in the sectors indicated, and the edges between shades are mergers
  (Sec.~\ref{sec:merger}). Red curve: extremal black holes. Dashed curve: sign change of the
  heat capacity, which is positive below it.}
  \label{fig:cubic}
\end{figure}

We illustrate these results in the simplest theory with a dynamical cubic term,
$D=7$ with $W(\psi)=\psi+\tilde\alpha_2\psi^2+\tilde\alpha_3\psi^3$. Measuring
lengths in units of $|\tilde\alpha_3|^{1/4}$ leaves the sign
$s=\operatorname{sgn}\tilde\alpha_3$ and two parameters,
\begin{equation}
  a=\frac{\tilde\alpha_2}{|\tilde\alpha_3|^{1/2}},\qquad
  m=\frac{\mu}{|\tilde\alpha_3|},
  \label{eq:am}
\end{equation}
so that $W=\psi+a\psi^2+s\psi^3$ and, with $y=r_h^2$, the outer horizon is the
largest root of $m=y^2+ay+s$. Figure~\ref{fig:cubic} classifies all black holes
of the theory in the $(a,m)$ plane.

The classification is exact. Since $r\psi'=-(D-1)W/W_\psi$ contains neither $r$
nor $\mu$, the speeds $c_A$ of Sec.~\ref{sec:perturbations}, which involve only $rT'/T$ and
$r^2T''/T$, depend on the radius only through $\psi$. The exterior of a black
hole is the interval $0<\psi\le\psi_h=r_h^{-2}$, so sector $A$ is hyperbolic
exactly when $\psi_h$ lies below the first point where $c_A(\psi)$ changes sign
or diverges, a root of a polynomial in $\psi$. This defines a threshold mass for
each sector. The effective light rings are counted from
$V_A=c_A\,[(W/m)^{1/3}-\psi]$ outside the horizon.

Several boundaries are explicit. For $s=+1$ and $a\ge0$, horizons exist only for
$m>1$, the mass gap of the critical dimension $D=2N+1$~\cite{Camanho:2011rj}; for
$-\sqrt3<a<0$ the lower edge is the extremal curve $m=1-a^2/4$ of Sec.~\ref{sec:revised-extremal}.
A regular exterior, $W_\psi>0$, requires $m>a^2-2s-a\sqrt{a^2-3s}$ when $s=-1$,
or when $s=+1$ and $a<-\sqrt3$. For $s=+1$, $T'$ vanishes outside the horizon
exactly when $|a|<\sqrt3$ and $m<4-a^2$, while for $s=-1$ there are no ghosts.
Finally, the heat capacity has the sign of $-2y^3+ay^2+(18s-2a^2)y+3as$. For
$s=+1$ it is positive in a band above the lower edge of the black-hole region,
bounded by the dashed curve of Fig.~\ref{fig:cubic}, which reaches $m=10$ at
$a=0$. For $s=-1$ it is negative for every regular black hole.

For $\tilde\alpha_3>0$ the scalar sector is the most restrictive. It is
hyperbolic only above a mass that is about $27$ at $a=0$, peaks near $69$ at
$a\approx3$, and falls to about $5$ at large $a$. As Sec.~\ref{sec:add-hyperbolicity-heat-capacity} requires, every
black hole with positive heat capacity lies below this threshold. In the range
shown, fully hyperbolic black holes have $m\gtrsim2.7$, a value reached only
near $a\approx-1.6$, where a narrow band has a stable tensor ring. For
$a\gtrsim4.4$, the black holes just above the scalar threshold have a stable
scalar ring, and from $a\approx9$ stable rings appear in several sectors at
once, vector rings only together with scalar ones. For $\tilde\alpha_3<0$, the
vector and scalar sectors are hyperbolic throughout the regular region, and the
tensor sector sets the boundary, at $m\approx25$ for $a=0$ and $m\approx12$ near
$a\approx2$. For $a\gtrsim3.2$, the black holes just above it have a stable
scalar ring.

In both cases, black holes near the mass gap, the regularity bound or
extremality lose hyperbolicity, and a hyperbolic exterior requires a mass well
above the scale set by $\tilde\alpha_3$. Where the exterior is ghost-free, the
photon sphere remains unique and unstable (Sec.~\ref{sec:penrose-photon-convergence}), so the stable rings found
here are invisible to null geodesics.

\section{Conclusions}
\label{conclusion}

We have studied the high-frequency dynamics of gravitational perturbations of static, spherically symmetric Lovelock black holes through the Penrose limits of the effective metrics on which the three graviton polarizations propagate. The principal part of each sector, read directly from the quadratic action, depends on the background only through $T=r^{D-3}W_\psi$ and its first two derivatives, and all three sectors are free of ghosts exactly when $T'>0$. Because the limit is taken after linearizing on the black hole, the plane wave seen by each polarization near one of its light rings retains the full Lovelock polynomial, whereas linearizing on the plane-wave limit of the spacetime would remove all principal contributions of cubic and higher order. Fixed by the orbital frequency and the Lyapunov exponent of the ring, this plane wave describes the damped resonances of unstable rings, the trapped modes of stable ones and the phase $-\pi(D-3)/2$ acquired at each caustic. Continued to negative minima of the effective potential, it gives modes that grow at a rate proportional to $L$. Since real light rings give only damped or oscillating modes, eikonal growth requires $c_A<0$ somewhere in the exterior, and the eikonal instability reported for small Lovelock black holes~\cite{Takahashi:2009dz,Konoplya:2008ix,Takahashi:2009xh,Takahashi:2010gz,Konoplya:2017lhs} is the mode-analysis signature of the loss of hyperbolicity identified in~\cite{Reall:2014pwa}.

The photon sphere of the spacetime is controlled by vector gravitons. For regular, ghost-free, asymptotically flat black holes with a nonextremal horizon, it is unique and unstable. At any photon sphere, $\lambda_\gamma^2/\Omega_\gamma^2=(D-3)\,c_V(r_\gamma)$, so a stable photon sphere requires a vector sector that is not hyperbolic. The same coefficient controls null focusing: the Ricci curvature defocuses nonradial null rays exactly where vector gravitons are superluminal, a vacuum counterpart of the link between superluminality and violations of the null energy condition~\cite{Dubovsky:2005xd,Izumi:2014loa}. The eikonal spectra of the three polarizations nevertheless differ from that of the photon sphere. A Lovelock correction of any order splits their oscillation frequencies from $\Omega_\gamma$ at first order in its coupling, whereas at this order their damping rates split only for cubic and higher corrections; the degeneracy found in Gauss--Bonnet gravity~\cite{Konoplya:2017wot,Chowdhury:2024uzd} is therefore not generic. Nonperturbatively, the effective light rings of a sector with $c_A(r_h)>0$ are odd in number, with one more maximum than minimum of $V_A$, as for the light rings of four-dimensional black holes~\cite{Cunha:2020azh,Wei:2020rbh}. When a stable and an unstable effective ring merge, the quadratic limit breaks down and the damping rate of the resonances scales as $L^{-1/5}$.

Hyperbolicity, in turn, constrains the black holes themselves. A zero of $T'$ in the exterior makes $c_T$ and $c_S$ diverge with opposite signs, so tensor and scalar hyperbolicity alone rules out ghosts. An exact identity expresses the variation of the horizon temperature along a family of black holes with fixed couplings as an integral of the scalar speed over the exterior. As a consequence, a regular black hole with positive heat capacity, or at a turning point of its temperature, cannot have a hyperbolic exterior. For black branes, local thermodynamic stability goes together with dynamical stability~\cite{Gubser:2000mm,Reall:2001ag,Hollands:2012sf}; for Lovelock black holes, positive heat capacity instead signals the failure of hyperbolicity. Degenerate horizons have the same effect: $c_V<0$ just outside extremal and near-extremal horizons, so the uncharged extremal black holes allowed by cubic and higher Lovelock terms~\cite{Dehghani:2005vh,Camanho:2011rj} are not hyperbolic and cannot be approached by a smooth family of black holes with hyperbolic exteriors.

The cubic theory in seven dimensions shows how restrictive these conditions are. Black holes near the mass gap, the regularity bound or extremality are not hyperbolic, and a hyperbolic exterior requires a mass well above the scale set by the cubic coupling. Hyperbolicity does not, however, exclude stable effective light rings: above this threshold they appear in all three sectors, sometimes simultaneously, while the photon sphere remains unique and unstable. These rings are invisible to null geodesics, yet they trap gravitational modes whose frequencies are real at quadratic order.

Several questions remain open. The Penrose limit fixes the spectrum near each ring, but the global quasinormal spectrum requires matching to the rest of the exterior, and the slow leakage of modes trapped at stable rings lies beyond the quadratic limit. Whether these long-lived modes trigger a nonlinear instability, as argued for ultracompact objects~\cite{Cardoso:2014sna,Keir:2014oka}, is a natural question for black holes whose exteriors are hyperbolic. Since each polarization refocuses after half of its own orbital period, the splitting between polarizations should also be visible in the time domain, through the caustic structure of the Green function~\cite{Zenginoglu:2012xe,Harte:2012uw}. Finally, the plane-wave construction uses no field equations, so it applies to other theories in which perturbations propagate on effective metrics, such as Horndeski theories~\cite{Papallo:2017qvl,Kovacs:2020ywu}.

\section*{Acknowledgments}
The work is supported by ANID FONDECYT Regular Grants Nos.~1262002 and 1262349 (Chile). M.R.R. acknowledges support from ANID Beca de Doctorado Nacional, Folio No.~21240319. L.T.P. acknowledges support from ANID Doctorado Nacional No.~21261876.

\bibliographystyle{unsrtnat}
\bibliography{bibliography}

\end{document}